\documentclass[aps,prb,twocolumn,superscriptaddress,amsmath,amssymb]{revtex4-2}
\usepackage{graphicx}
\ProvideTextCommandDefault{\DJ}{\leavevmode\rlap{\kern.02em\vrule height.365em depth-.325em width.33em}D}
\newcommand{\mpair}{m}
\newcommand{\Npart}{N}
\newcommand{\Nphi}{N_\phi}
\newcommand{\Nphieff}{N_\phi^{*}}
\newcommand{\Qeff}{Q^{*}}
\newcommand{\Euler}{\chi}
\newcommand{\Shift}{\mathcal{S}}
\newcommand{\nfill}{p}
\newcommand{\filling}{\nu}
\newcommand{\nch}{n}
\newcommand{\flux}{\Phi}
\newcommand{\kernel}{M}
\newcommand{\csk}{\kappa}
\newcommand{\perm}{O}
\newcommand{\Fix}{\mathrm{Fix}}
\newcommand{\Gsym}{G}
\newcommand{\weight}{\omega}
\newcommand{\heading}{h}
\newcommand{\hop}{\varphi}
\newcommand{\curv}{K}
\newcommand{\nside}{|f|}
\newcommand{\abare}{\tilde a}
\newcommand{\astat}{a}
\newcommand{\astar}{a_{\star}}
\newcommand{\lift}{\ell}
\newcommand{\rbar}{\bar r}
\newcommand{\Bmat}{B}
\newcommand{\Dmat}{D}
\newcommand{\jpath}{j}
\newcommand{\Hmat}{H}
\newcommand{\Rmat}{R}
\newcommand{\Xmat}{X}
\newcommand{\Rstar}{R_{\star}}
\newcommand{\gathfrac}{\lambda}
\newcommand{\edgek}{\mathcal K}
\newcommand{\PV}{P_V}
\newcommand{\PF}{P_F}
\newcommand{\Wmat}{W}
\newcommand{\region}{\Omega}
\newcommand{\rotangle}{\theta}
\begin{document}
\title{Spin connection of composite fermions from lattice flux attachment}
\author{Jian Wang}
\email{jianwang7869@ustc.edu.cn}
\affiliation{School of Physical Sciences, University of Science and Technology of China, Hefei, Anhui 230026, China}
\affiliation{International Center for Quantum Design of Functional Materials (ICQD), University of Science and Technology of China, Hefei, Anhui 230026, China}
\begin{abstract}
Flux attachment on a lattice can turn the fractional quantum Hall problem into an integer one, usually with a Chern--Simons field that pairs the charge on each vertex with the flux through one face. However, this pairing fails on many common lattices. We split this problem into three layers: counting, symmetry, and framing (where the flux sits relative to its charge), and argue that only framing is a problem intrinsic to flux attachment. We construct a two-field theory that avoids the counting and symmetry problems and attaches an even number of flux quanta exactly and symmetrically on any lattice. Framing cannot be avoided, because a charge and its flux never sit at the same point of a lattice. In mean-field theory it shows up as a spin connection, whose curvature acts on composite fermions like a magnetic field. In numerical tests on lattice spheres at electron fillings $1/3$, $2/5$, and $2/3$, composite fermions at uniform density fill mean-field Landau levels at the same magnetic flux as in the continuum, but only with this spin connection.
\end{abstract}
\maketitle

\section{Introduction}\label{sec:intro}

Attaching an even number $2\mpair$ of flux quanta can turn each electron into a composite fermion and the fractional quantum Hall problem into an integer one~\cite{Jain1989,LopezFradkin1991,HLR1993}.
Fractional Chern insulators~\cite{Neupert2011,Sheng2011,Regnault2011} invite the same construction on a lattice, and several versions exist~\cite{KolRead1993,MollerCooper2009,MurthyShankar2012,SSF2018}.
An exact and local version uses a lattice gauge field with a Chern--Simons term~\cite{Fradkin1989,ES1992a,ES1992b}.
Kumar, Sun, and Fradkin extended it beyond the square lattice by pairing the charge on each vertex with the flux through one adjacent face~\cite{KSF2014,SKF2015}.
On the honeycomb and triangular lattices no one-to-one pairing exists~\cite{KSF2014,SKF2015}, and on the kagome lattice every pairing breaks the rotation symmetry~\cite{SSF2018}.
These failures raise a physical question: what does the pairing assume about a composite fermion, and is there new physics where this assumption fails?

\begin{figure*}[t]
\includegraphics[width=\textwidth]{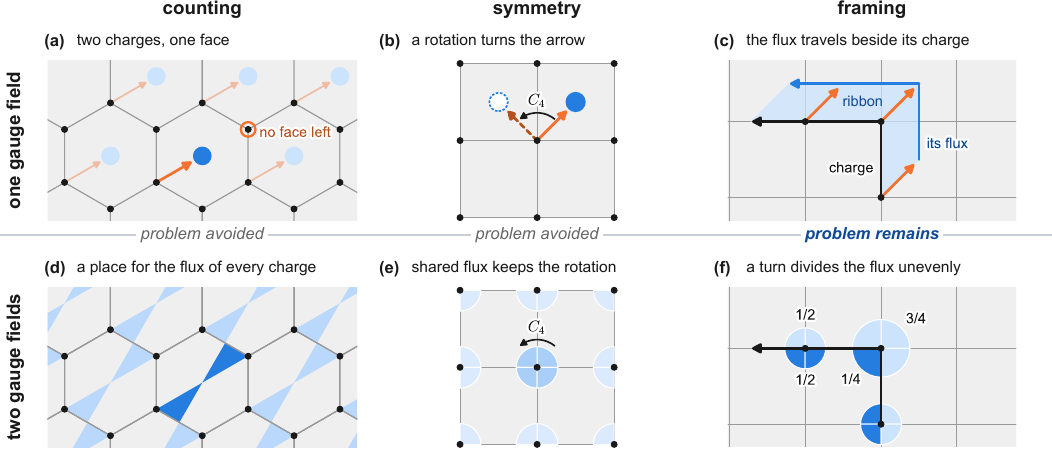}
\caption{The three layers of lattice flux attachment, with one gauge field (top) and with two (bottom).
Black dots are charges [in (c) and (f), successive positions of one charge], and blue marks their flux.
(a)~A honeycomb unit cell holds two vertices but one face.
Once every face is paired with the charge at its lower left (arrows), no face is left for the other charge (circled).
(b)~A fourfold rotation $C_4$ turns the arrow that pairs a charge with a face into another face (dashed).
(c)~The flux travels beside its charge, and the two paths form the edges of a ribbon.
(d)~When the faces are cut into triangles, the flux of every charge has a triangle of its own.
(e)~The flux is shared among the corners around the charge, and the rotation leaves it unchanged.
(f)~Where the path is straight, half of the flux lies on each side.
At the turn, one quarter lies on the left (dark) and three quarters on the right.
With a second field the counting and symmetry problems can be avoided, but the flux still does not sit on its charge.}
\label{fig:layers}
\end{figure*}

In effect, the pairing treats a composite fermion as a point, and the displacement between charge and flux as a regularization~\cite{SKF2015}.
To see whether this leaves out any physics, we split the problem into three layers (Fig.~\ref{fig:layers}).
Counting asks whether charge and flux have the same number of places, symmetry asks whether the flux can be placed without singling out a direction, and framing~\cite{ES1992b,SKF2015,Semenoff2026} asks where the flux sits relative to its charge.
The first two pose a problem only for some ways of attaching flux, but framing cannot be avoided, because a charge and its flux never sit at the same point of a lattice.
We therefore argue that only framing is a problem intrinsic to flux attachment.

The counting and symmetry problems arise when a single gauge field both carries the attached flux and records the charge on each vertex.
We prove that on a planar lattice with electrons on every vertex one field cannot do both locally without breaking every threefold, fourfold, and sixfold rotation symmetry.
A second gauge field can record the charge instead~\cite{KantorSusskind1991,Chen2021,BanksZhang2021,Das2023}.
We construct a two-field theory that avoids both problems on any lattice.
It attaches an even number of flux quanta exactly, and the flux can be spread symmetrically over the faces around the charge.

\label{par:third}That leaves framing.
A charge surrounded by its flux is not a point particle.
When its path turns, it can pick up a phase from its own flux, and an exact theory must compensate this with a phase on each hop.
Our main result is that this \emph{compensating phase} is $\mpair$ times a lattice spin connection.
A spin connection is to the curvature of a surface what a vector potential is to a magnetic field.
In the continuum, composite fermions are known to couple to a spin connection~\cite{CYF2014,GCYAF2015}.
On the lattice, the coupling follows from the exact attachment and can be traced to where the flux sits.

In mean-field theory the flux is averaged and no longer moves with the charge, but the spin connection remains.
Framing thus shows up as a spin connection, whose curvature acts on composite fermions like a magnetic field.
This is the physics that the point-particle picture leaves out.
In numerical tests on lattice spheres at electron fillings $1/3$, $2/5$, and $2/3$, composite fermions at uniform density fill mean-field Landau levels at the same external magnetic flux as in the continuum, but only with this spin connection.

Section~\ref{sec:single} treats one gauge field, Sec.~\ref{sec:two} two gauge fields, Sec.~\ref{sec:connection} the spin connection, and Sec.~\ref{sec:effect} its effect on composite fermions.
The appendices contain proofs and numerical details.

\section{One gauge field and its three limitations}\label{sec:single}

We begin with a single Chern--Simons field on a lattice in the plane whose vertices are all electron sites.
In the general form of Sun, Kumar, and Fradkin~\cite{SKF2015} its action is
\begin{equation}
S=\int\!dt\left[\astat_0^{\mathsf T}\left(\csk\,\kernel\flux-\nch\right)+\tfrac{\csk}{2}\,\astat^{\mathsf T}\edgek\,\dot{\astat}\right] ,
\label{eq:action}
\end{equation}
where $\csk$ is the coupling constant.
The columns $\nch$, $\astat_0$, $\astat$, and $\flux$ hold the charges and potentials on the vertices, the link variables on the edges, and the fluxes of $\astat$ through the faces.
We set $\hbar=1$, count fluxes in flux quanta, and give phases and actions in units of $2\pi$.
The matrix $\kernel$, which we call the kernel, ties faces to vertices, and gauge invariance relates the antisymmetric matrix $\edgek$ to $\kernel$.
Varying $\astat_0$ gives the Gauss law
\begin{equation}
\nch=\csk\,\kernel\,\flux .
\label{eq:gauss}
\end{equation}
Kumar, Sun, and Fradkin pair each vertex with one adjacent face~\cite{KSF2014,SKF2015}, which we draw as an arrow from the charge to its flux [Fig.~\ref{fig:layers}(b)].
For $\csk=1/(2\mpair)$ the paired face then holds $2\mpair$ flux quanta for each electron.

This single field has two jobs.
Its flux is attached to the electrons, and by the Gauss law it must also record the charge on every vertex.
One field can do both only if charge and flux determine each other, and in a local theory they should do so locally.
We therefore require that the kernel and its inverse both be local, with entries that vanish or decay exponentially at large distance.
This requirement leads to the counting and symmetry problems.

\label{par:thmA}\textit{Theorem A.}---Suppose that every vertex is an electron site and that a local kernel with a local inverse gives a Gauss law that respects a group $\Gsym$ of translations and rotations of the lattice.
Then a unit cell holds as many vertices as faces, and no rotation in $\Gsym$ fixes a vertex or maps a face to itself.

The argument is simple, and Appendix~\ref{app:proofs} makes it precise.
In a large disk, charges and fluxes fix each other up to corrections from the rim.
The numbers of vertices and faces must therefore agree, as Sun, Kumar, and Fradkin found~\cite{SKF2015}.
The honeycomb lattice, with two vertices and one face per cell, fails this count [Fig.~\ref{fig:layers}(a)], and so does the triangular lattice, with one vertex and two faces~\cite{KSF2014,SKF2015}.
For a rotation, where the rim plays no role, the same argument shows that equal numbers of faces and vertices stay in place.
The only point that stays in place is the center of the rotation, which cannot be a vertex and lie inside a face at once, so both numbers are zero.
The center then lies on an edge, which the rotation must reverse, so the rotation is twofold.
On any planar lattice with electrons on every vertex, the Gauss law of a single field that does both jobs locally therefore breaks every threefold, fourfold, and sixfold rotation.

For a pairing the reason can be seen in Fig.~\ref{fig:layers}(b), where the rotation turns the arrow of a charge into another face.
Sohal, Santos, and Fradkin found that every pairing breaks the rotations of the kagome lattice~\cite{SSF2018}.
With one field, sharing the flux of a charge among several faces does not help.
A kernel that averages the flux over the four faces around each vertex of the square lattice, known from a symmetric single-field action with charges on the dual lattice~\cite{Zhang2022}, keeps the rotations.
A flux that alternates in sign from one column of faces to the next, however, averages to zero at every vertex, so the charges no longer fix the flux.

Framing is a limitation of a different kind.
When a charge moves, the flux in the face beside it travels along a neighboring path, and the two world lines form the edges of a ribbon [Fig.~\ref{fig:layers}(c)]~\cite{Semenoff2026}.
The choice of such a ribbon is what the continuum theory calls a framing~\cite{Witten1989}.
The phase that a Chern--Simons field gives a moving charge contains the self-linking of the charge's world line, which is defined only after a framing or another prescription is chosen.
On a lattice, the place of the flux makes this choice~\cite{ES1992b,SKF2015,Semenoff2026}.
The rotation of Fig.~\ref{fig:layers}(b) changes the framing.
Four such rotations along the path wind the flux once around the charge and change the self-linking by one unit~\cite{Semenoff2026,XuChen2025}.

Unlike counting and symmetry, framing does not come from the two jobs of the field.
In the continuum, the Gauss law puts the flux on top of the charge, and splitting them is a regularization~\cite{SKF2015}.
On a lattice, the charge sits on a vertex and the flux passes through a face, so they are split from the start.
To find out what this split means, we first avoid the other two problems with a second field that records the charge.

\section{Two gauge fields: attachment on any lattice}\label{sec:two}

We now construct a two-field theory that avoids the counting and symmetry problems on any lattice.
One field records the charge, so $2\mpair$ flux quanta can be attached to each electron exactly, with no condition on the lattice.
The flux can then be shared among the surrounding faces with weights that respect the rotations.

\subsection{Exact attachment}\label{sec:exact}

The lattice may now lie in the plane, on a torus, or on any closed oriented surface.
We cut every face into triangles, each spanned by a vertex, the midpoint of an edge at that vertex, and the center of the face.
At each vertex we mark one of its triangles to hold the flux attached to a particle there [Fig.~\ref{fig:layers}(d)].
A triangle touches only one vertex of the lattice, so every charge has its own place for its flux, whatever the numbers of vertices and faces.

The triangles form a mesh with two real fields on its edges, $b$ and $\abare$, which obey $[b_e,\abare_{e'}]=(i/2\pi)\delta_{ee'}$.
One of them, $b$, records the charge, and its conjugate $\abare$ carries flux.
The entry of the incidence matrix $\Dmat$ is $+1$ if an edge ends at a vertex and $-1$ if it starts there.
That of $\Bmat$ is $+1$ if an edge runs counterclockwise around a triangle and $-1$ if it runs clockwise.
The Gauss laws are
\begin{equation}
\Dmat b-s=\nch,\qquad \Bmat\abare-\tau=\mpair\,r\,\nch ,
\label{eq:twogauss}
\end{equation}
where $\nch$ is the column of particle numbers and the matrix $r$ sends each vertex to its mark (Appendix~\ref{app:map} also marks edge midpoints and face centers).
The integer fields $s$ on the vertices and $\tau$ on the triangles make integer shifts of $b$ and $\abare$ unobservable (Appendix~\ref{app:map}).
The first law records the charge, and the second places $\mpair$ flux quanta per particle at its mark, half of the $2\mpair$ to be attached.

When a charge moves along a path, its flux has to move from mark to mark.
A matrix $\Rmat$ with integer entries turns the path of the charge into a path of the flux (Appendix~\ref{app:map}).
Particles feel a combined field with all $2\mpair$ flux quanta per particle,
\begin{equation}
\astat=\abare+\mpair\Rmat^{\mathsf T}b ,\qquad \Bmat\astat-\lift=2\mpair\,r\,\nch ,
\label{eq:flux}
\end{equation}
with the integers $\lift=\tau+\mpair\,r\,s$.
The other half of the flux comes from $b$, because $\Bmat\Rmat^{\mathsf T}=r\Dmat$ turns the charge that $b$ records into flux at the marks.
An electron hop from $u$ to a different vertex $v$ becomes
\begin{equation}
c^\dagger_vc_u\mapsto f^\dagger_v\,U(\jpath)\,f_u,\qquad
U(\jpath)=(-1)^{\mpair}\,e^{-2\pi i\,\jpath^{\mathsf T}\astat} ,
\label{eq:Uhop}
\end{equation}
where $c_v$ annihilates an electron and $f_v$ a composite fermion at $v$.
The integer column $\jpath$ describes a path from $u$ to $v$ along mesh edges.
The hop operator $U(\jpath)$ moves $2\mpair$ flux quanta from the mark of $u$ to that of~$v$.

This attachment is exact.
The hop operators $U(\jpath)$ commute with one another.
On physical states they depend only on the end points of the path and multiply to one around a closed loop (Appendix~\ref{app:map}).
A particle that circles a marked triangle encloses a whole number of flux quanta and does not notice them.
On a finite mesh the physical states form exactly one copy of the electron Fock space, and every product of electron operators, including interactions and superconducting pairing terms, keeps its matrix elements.
Flux attachment in this form is a change of variables, useful for the approximations it suggests.

Because $b$ records the charge, the charge no longer has to be read off from the flux.
Theorem~A then does not apply, and the counting problem is gone.

Exact flux attachment is known from bosons on a space-time lattice~\cite{PryadkoZhang1996} and from lattice bosonization~\cite{CKR2018,Radicevic2021}.
Theories with two fields are also known, among them the lattice duality of Sun, Kumar, and Fradkin~\cite{SKF2015}.
Kantor and Susskind introduced particles with one end on the lattice and the other on its dual~\cite{KantorSusskind1991}.
Banks and Zhang used these particles to attach even flux exactly on the cubic space-time lattice~\cite{BanksZhang2021}.
With two fields, Das \textit{et al.} turn spins into fermions on lattices where no vertex--face pairing exists, and couple each hop symmetrically to the dual links around it~\cite{Das2023}.
Written in terms of $\astat$ and $b$, our gauge theory corresponds to Chen's doubled $U(1)$ Chern--Simons theory with his $n$ equal to $1$ and his $k$ equal to $-2\mpair$ [Eq.~(25) of Ref.~\cite{Chen2021}].
The present construction acts on the electron operators of any lattice and shows at each step where the flux sits, which is what we need next.

\subsection{Symmetric attachment}\label{sec:share}

Like an arrow, a mark singles out a direction and breaks every rotation about its vertex.
With two fields, however, the flux no longer has to say where the charge is, so it can be shared among the faces around the charge.
Each corner, where a face $f$ meets a vertex $v$, receives a share $\weight_f(v)\geq0$ of the flux of a charge at $v$, and these \emph{corner weights} sum to one around every vertex [Fig.~\ref{fig:layers}(e)].

To get from the mark into the corners, the flux has to cross edges of the mesh at $v$.
Seen from $v$, these edges are rays.
The first ray counterclockwise from the mark serves as the reference ray, which no flux crosses.
The part of the flux that crosses any other ray is then the weight swept counterclockwise from the reference ray to that ray (Appendix~\ref{app:map}).
This weight is the \emph{heading} $\heading_v$ of the ray [Fig.~\ref{fig:connection}(a)].
With the matrix $\Hmat_{ev}=\Dmat_{ve}\heading_v(e)$, the field
\begin{equation}
\astar=\astat+2\mpair\Hmat(\Dmat b-s) ,\qquad \Bmat\astar-\lift=2\mpair\,\rbar\,\nch
\label{eq:astar}
\end{equation}
carries the $2\mpair$ flux quanta of each particle shared among the surrounding corners.
The matrix $\rbar$ distributes a unit charge at $v$ according to the corner weights.
The commutators of $\astar$ are
\begin{equation}
\begin{aligned}
{}[(\astar)_e,(\astar)_{e'}]&=-\frac{i\mpair}{\pi}(\Rstar)_{ee'},\\
(\Rstar)_{ee'}&=\sum_v\Dmat_{ve}\Dmat_{ve'}\Big[\weight_v(e\to e')-\frac12\Big]
\end{aligned}
\label{eq:Rstar}
\end{equation}
for $e\neq e'$, where $\weight_v(e\to e')$ is the weight swept counterclockwise from $e$ to $e'$ at a common vertex $v$.
The marks have dropped out of these commutators.
Translations and rotations that permute the weights leave $\Rstar$ unchanged, and reflections reverse its sign, as expected of a Chern--Simons term.

Equal weights, which give all corners of a vertex the same share, respect every rotation of every lattice and thus avoid the symmetry problem.
So do \emph{metric weights}, which are the corner angles scaled to sum to one at each vertex.
If instead each vertex gives its whole weight to its mark, $\astar$ equals $\astat$.
This \emph{marked attachment} is as exact as a symmetric one, but like a pairing it puts all the flux on one side of the charge.
For rotations about a vertex the sharing is essential, not only the second field.
Sohal, Santos, and Fradkin also write their attachment with two fields but keep one face for each site~\cite{SSF2018}.
Their mean field breaks the rotations of the kagome lattice, and they suspect that this is an artifact of the mean field~\cite{SSF2018}.
With shared flux, a mean field can keep these rotations.

\subsection{What remains}\label{sec:remains}

Removing the two problems has not brought the flux any closer to its charge.
At a mark, all the flux sits on one side of the charge.
Shared symmetrically, it sits on all sides, but none of it sits on the charge itself.

We read the place of the flux around its charge as the framing of flux attachment.
A mark acts like a ribbon, because it says on which side of the charge the flux travels.
Sharing the flux with metric weights singles out no side.
It resembles another prescription, that of Polyakov~\cite{Polyakov1988}, which uses the metric instead of a ribbon and is also known on the cubic space-time lattice~\cite{Chen2021,XuChen2025}.
The self-linking is then no longer an integer and changes with the shape of the path.

Figure~\ref{fig:layers}(f) shows what this means for a moving charge whose flux is shared.
The fluxes on the left and on the right of its path contribute to its phase with opposite signs.
Where the path turns, more flux in general lies on one side, so the two contributions do not cancel.
The charge then in effect winds part of the way around its own flux.
An electron has no flux of its own to wind around, so an exact theory must compensate this winding.
What compensates it is a spin connection, as we now show.

\section{From framing to a spin connection}\label{sec:connection}

\subsection{The phase of a turning path}\label{sec:phase}

\begin{figure}[t]
\includegraphics[width=\columnwidth]{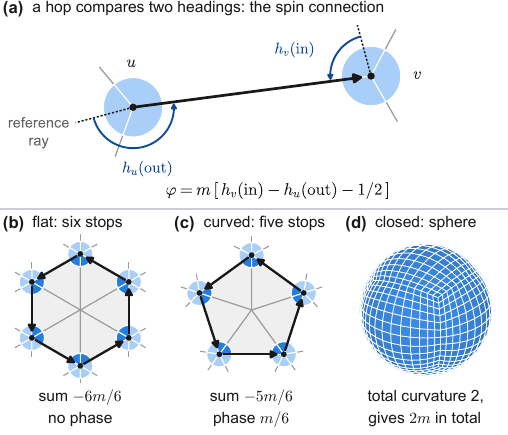}
\caption{Framing as a spin connection.
(a)~A hop from $u$ to $v$ compares two headings, the weights swept counterclockwise from the reference rays (dotted) to the path.
(b)~Loop around a vertex of the triangular lattice with metric weights.
At each of the six stops one third of the flux (dark) lies on the left of the path, so the stop contributes $-\mpair/6$, and the sum $-\mpair$ is no phase.
(c)~A loop around a fivefold vertex has only five such stops, and the sum $-5\mpair/6$ equals $\mpair/6$ modulo one, which is $\mpair$ times the enclosed curvature.
(d)~The lattice sphere of Sec.~\ref{sec:spheres}, over which metric weights spread the curvature almost in proportion to the area.
On every sphere the curvature adds up to 2, and $\mpair$ times the curvature to $2\mpair$.}
\label{fig:connection}
\end{figure}

Written in terms of $\astar$, the exact hop of Eq.~\eqref{eq:Uhop} splits into two factors.
For a hop along an edge from $u$ to $v$ with no other particle at the two vertices,
\begin{equation}
\begin{aligned}
U(\jpath)&=e^{2\pi i\hop}\,e^{-2\pi i\,\jpath^{\mathsf T}\astar},\\
\hop&=\mpair\left[\heading_v(\mathrm{in})-\heading_u(\mathrm{out})-\tfrac12\right] .
\end{aligned}
\label{eq:hop}
\end{equation}
Here ``out'' is the ray at $u$ along which the particle leaves, and ``in'' is the ray at $v$ that points back along its path [Fig.~\ref{fig:connection}(a)].
The second factor is the hop in the shared flux, and $\hop$ is the compensating phase in units of $2\pi$ (Appendix~\ref{app:map} treats longer paths and occupied vertices).
The corner weights enter both factors but cancel in the product, so every choice of weights describes the same electrons.

The meaning of $\hop$ becomes clear when hops follow one another.
We say that a particle stops at a vertex if one hop ends and the next begins there.
For a closed sequence of hops the headings at each stop $x$ combine into the weight $\weight_L(x)$ on the left of the path, and the reference rays drop out,
\begin{equation}
\sum_{\mathrm{loop}}\hop\equiv\mpair\sum_{\mathrm{stops}\ x}\left[\weight_L(x)-\tfrac12\right]\pmod 1 .
\label{eq:loop}
\end{equation}
A stop contributes nothing if the path divides the flux evenly.
A turn in general leaves more flux on one side and therefore contributes a phase.
With metric weights on a flat lattice, a left turn by an angle $\rotangle$ contributes $-\mpair\rotangle/2\pi$, which is $-\mpair/4$ for the path of Fig.~\ref{fig:layers}(f).
The compensating phase thus keeps track of the turns.

\subsection{A connection and its curvature}\label{sec:gauss}

Two properties make $\hop$ a connection.
Reversing the hop gives $-\hop-\mpair$, which equals $-\hop$ modulo one because $\mpair$ is an integer.
Turning the reference ray at each vertex $v$ counterclockwise by a weight $\alpha_v$ changes $\hop$ by $\mpair(\alpha_u-\alpha_v)$.
At fixed $\astar$, the new fermions $\tilde f_v=e^{2\pi i\mpair\alpha_v}f_v$ then hop with the old $\hop$ again.
A field of spin $\mpair$ responds in the same way to a rotation of its local frame.
The reference rays play the role of the frames, and $\hop$ is $\mpair$ times the connection that compares them, namely the spin connection of the corner weights.

The curvature of this connection appears on closed paths.
On a flat surface the turns of a path around a disk add up to a full turn, so with metric weights the terms in Eq.~\eqref{eq:loop} sum to $-\mpair$, which is no phase [Fig.~\ref{fig:connection}(b)].
On a curved surface the turns add up to a full turn minus the enclosed curvature, and $\mpair$ times this curvature is left as a phase [Fig.~\ref{fig:connection}(c)].
The following theorem extends this statement to any lattice and any corner weights.

\label{par:thmB}\textit{Theorem B.}---Let $\region$ be a disk made of whole faces of the lattice.
For a particle that goes around its boundary once, counterclockwise, and stops at every vertex,
\begin{equation}
\begin{aligned}
\sum_{\partial\region}\hop&\equiv\mpair\sum_{f\in\region}\curv_f\pmod 1,\\
\curv_f&=\sum_{v\in f}\weight_f(v)-\frac{\nside}{2}+1 ,
\end{aligned}
\label{eq:gb}
\end{equation}
where $\nside$ is the number of sides of $f$.
On a closed surface $\sum_f\curv_f=\Euler$, the Euler characteristic.

The proof in Appendix~\ref{app:proofs} counts corners with Euler's formula.
We call $\curv_f$ the \emph{combinatorial curvature} of the face.
It compares the weights at the corners of the face with the angles of a flat polygon, which add up to $\nside/2-1$ turns.
Such curvatures and connections built from normalized angles are known in discrete geometry~\cite{CDS2010,KCPS2013,Keller}.
For triangular faces with metric weights, our connection and the sum of its curvature over a closed surface are those of Kn{\"o}ppel \textit{et al.}~\cite{KCPS2013}.
For equal weights, $\curv_f$ is the face curvature of a tessellation~\cite{Keller}.
In flux attachment the connection comes out of the hop operators.

A single particle that goes once around a face shows what the phase compensates.
Its hops multiply to one (Appendix~\ref{app:map}).
The compensating phases contribute $\mpair\curv_f$, so the factors $e^{-2\pi i\jpath^{\mathsf T}\astar}$ contribute $-\mpair\curv_f$, which is in general fractional.
This is the phase that the particle collects from the flux it carries.

\subsection{The same coupling in the continuum}\label{sec:continuum}

In the continuum, Cho, You, and Fradkin found that flux attachment has to be modified in a curved space~\cite{CYF2014}.
They start from the writhe of the world line of a charge--flux composite, which is the self-linking number minus the twist of a frame carried along the line.
This twist, which counts the winding of the charge around the flux, couples the composite to the spin connection~\cite{CYF2014}.
In our notation, composite fermions then feel the external field, $-2\mpair$ flux quanta per particle, and $\mpair$ times the spin connection~\cite{CYF2014}.
Equation~\eqref{eq:gb} is the lattice form of this coupling, in which the compensating phase plays the part of the twist.
On the lattice, the coupling follows from the exact attachment, so we can see where it comes from.
It is there because the flux sits around the charge and not on it, and its strength is half the number of attached flux quanta.
Attaching an even number of flux quanta makes $\mpair$ an integer, so a full turn of the path changes the phase by a multiple of $2\pi$ and no spin structure enters.
A quantized Chern--Simons theory can also have a framing anomaly, a gravitational term that we do not treat here~\cite{GCYAF2015,GCYAF2015E,XuChen2026}.

\subsection{When the phase can be gauged away}\label{sec:remove}

A redefinition of the fermion phases leaves every loop sum unchanged.
For hops along the edges of a simply connected region, it can remove $\hop$ if and only if $\mpair\curv_f$ is an integer for every face (Appendix~\ref{app:proofs}).
Two familiar cases meet this condition and hide the spin connection.

The first is a flat lattice without boundary, where metric weights give $\curv_f=0$ on every face.
With one orbital per vertex and hops along the bonds, a fixed redefinition of the fermions then leaves only the Peierls form $\tilde f_v^\dagger e^{-2\pi i\jpath^{\mathsf T}\astar}\tilde f_u$.
In the plane this form is equivalent to the familiar singular gauge transformation by polar angles~\cite{MurthyShankar2003}.
The second is the marked attachment if $\mpair$ is even or if every face has an even number of sides.
A sweep from the reference ray never crosses the mark, so all headings vanish and every hop has $\hop=-\mpair/2$, which is only a sign.
Either condition lets us remove this sign in the plane or on a sphere, and charge and flux then move together like a point particle.

For shared flux on a curved surface, the phase in general remains.
The compensating phases of a loop around a fivefold vertex of the triangular lattice sum to $\mpair/6$ modulo one if the weights away from this vertex are the metric weights of the undistorted lattice [Fig.~\ref{fig:connection}(c)].
The weights at the vertex itself cannot remove this phase, because Eq.~\eqref{eq:gb} contains only their sum.
The curvatures on a closed surface sum to $\Euler$ for every choice of weights, so on a sphere the phases $\mpair\curv_f$ always add up to $2\mpair$ [Fig.~\ref{fig:connection}(d)].

\section{Effect of the spin connection on composite fermions}\label{sec:effect}

\subsection{Curvature as a magnetic field}\label{sec:meanfield}

As long as the theory is exact, the compensating phase only undoes a winding.
It gains effects of its own once the attached flux is averaged.
The mean field replaces $\astar$ in the exact hop of Eq.~\eqref{eq:hop} by a classical connection that carries the average attached flux.
In this average the flux of a particle no longer moves with the particle, so the factor with $\astar$ no longer contains the winding.
We take one orbital per vertex and hops along the bonds.
The compensating phase then depends only on the path of the particle and not on the other particles, so it stays, and nothing is left to cancel it.

A composite fermion that goes counterclockwise around a face then picks up the phase
\begin{equation}
\flux^{*}_f=\flux^{\mathrm{ext}}_f-2\mpair(\rbar\bar n)_f+\mpair\curv_f ,
\label{eq:facephase}
\end{equation}
where $\flux^{\mathrm{ext}}_f$ is the external flux through the face and $(\rbar\bar n)_f$ the mean number of particles assigned to its triangles.
The first two terms are the usual effective field of composite fermions, the external field reduced by the attached flux.
The third term comes from the spin connection.
Curvature acts on composite fermions like a magnetic field, with $\mpair$ flux quanta for each full turn of curvature.
In a crystal, curvature sits at disclinations.
A disclination with missing angle $\rotangle$ acts like an additional flux $\mpair\rotangle/2\pi$ if we use the metric weights of the undistorted lattice away from its core.
For a fivefold vertex of the triangular lattice, this flux is $\mpair/6$.

The corner weights divide the phase of a hop between $\astar$ and $\hop$, and Appendix~\ref{app:map} describes a further freedom in this division.
While the exact theory keeps both parts, the mean field averages only the first, so the weights now matter.
We use metric weights, which respect the symmetry of the lattice.
On a flat lattice at vanishing density they also leave the particle free, as they should, because a single electron has no flux of its own.
Equal weights fail this test on the kagome lattice.
There $\curv_f$ is $1/4$ on the triangles and $-1/2$ on the hexagons, so even a single particle would in general feel a staggered flux.

\subsection{Jain's flux on a closed surface}\label{sec:jain}

On a closed surface the spin connection can change the total flux.
With total external flux $\Nphi$ and $\Npart$ particles, the phases of Eq.~\eqref{eq:facephase} add up to
\begin{equation}
\Nphieff=\sum_f\flux^{*}_f=\Nphi-2\mpair\Npart+\mpair\Euler .
\label{eq:degree}
\end{equation}
A lattice fermion cannot distinguish $\flux^{*}_f$ from $\flux^{*}_f+1$, but the total is unambiguous for the fermion if every phase is small.
On a smooth surface that is divided finely enough, with weights that follow its geometry, all three terms in Eq.~\eqref{eq:facephase} are small and this condition is met.

Equation~\eqref{eq:degree} is also what Jain's construction~\cite{Jain1989} gives on a closed surface.
On a surface with Euler characteristic $\Euler$ the lowest Landau level holds $\Euler/2$ more states than flux quanta when the flux is large enough~\cite{IengoLi1994}, so $\Npart$ particles that fill it enclose $\Npart-\Euler/2$ flux quanta.
Jain multiplies the wave function of the composite fermions by the $2\mpair$-th power of this filled level, which takes up $2\mpair(\Npart-\Euler/2)$ of the external flux quanta and leaves $\Nphi-2\mpair\Npart+\mpair\Euler$.
In the continuum, the same total follows from the coupling of Cho, You, and Fradkin~\cite{CYF2014}.

On the sphere $\Euler=2$, and Eq.~\eqref{eq:degree} gives $\Nphi-2\mpair(\Npart-1)$.
Simon and Halperin obtained this count from the rule that ``the quasiparticle does not see the flux bound to itself''~\cite{SimonHalperin1994}.
Taken literally, the rule replaces $\Npart$ by $\Npart-1$ on every surface, whereas the compensating phase replaces it by $\Npart-\Euler/2$, which is $\Npart$ on a torus, as in the wave functions constructed there~\cite{PuWuJain2017}.
The $2\mpair$ flux quanta that the rule supplies on the sphere thus come from the curvature.

Filling $\nfill$ composite-fermion Landau levels on the sphere~\cite{Haldane1983,SimonHalperin1994} takes $\Npart=\nfill\Nphieff+\nfill^2$ particles, where a negative $\nfill$ stands for a negative effective flux.
The external flux is then $\Nphi=\Npart/\filling-\Shift$ with the electron filling $\filling=\nfill/(2\mpair\nfill+1)$ and the shift $\Shift=\nfill+2\mpair$, in agreement with the known values~\cite{Haldane1983,WenZee1992,SimonHalperin1994}.
The spin connection contributes $2\mpair$ to this shift.

\subsection{Test on lattice spheres}\label{sec:spheres}

\begin{figure}[t]
\includegraphics[width=\columnwidth]{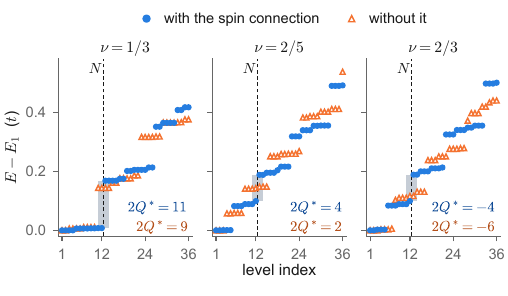}
\caption{Composite-fermion mean-field levels on a lattice sphere with 866 sites, $\Npart=12$ particles at uniform density, and $\mpair=1$, sorted and measured from the lowest level in units of the hopping $t$.
With the spin connection (circles) the levels form shells of $|2\Qeff|+1$, $|2\Qeff|+3,\ldots$ states with $2\Qeff=11$, $4$, and $-4$, and a shell closes at $\Npart$ (dashed line).
The gray bar marks the gap above level $\Npart$.
Without the spin connection (triangles) $2\Qeff$ is lower by $\mpair\Euler=2$, so $\Npart$ falls inside a shell.}
\label{fig:sphere}
\end{figure}

We now test whether composite fermions respond to the total flux of Eq.~\eqref{eq:degree}.
Our spheres are made by projecting a cube whose faces are divided into $12\times12$ or $16\times16$ squares, which gives 866 or 1538 sites.
Composite fermions with $\mpair=1$ hop along the edges with amplitude $t$, every face carries the same external flux, and the mean density is uniform over the vertices.
Figure~\ref{fig:sphere} shows the lowest levels for 866 sites and $\Npart=12$ at $\filling=1/3$, $2/5$, and $2/3$, where the formula above gives $\Nphi=33$, $26$, and $18$.

With the spin connection, the levels group into shells of $|2\Qeff|+1$, $|2\Qeff|+3,\ldots$ states, which are the Landau levels of a sphere with $2\Qeff=\Nphieff$.
The three fillings give $2\Qeff=11$, $4$, and $-4$.
A shell closes at $\Npart$ in each case, which means that a large gap follows level $\Npart$ (Appendix~\ref{app:checks} gives the criterion).
Dropping the spin connection lowers $2\Qeff$ to $9$, $2$, and $-6$, so $\Npart$ falls inside a shell.
In this test, composite fermions at uniform density and at the external flux of the continuum thus fill mean-field Landau levels only with the spin connection.

Table~\ref{tab:sphere} in Appendix~\ref{app:checks} lists 12 settings that combine 866 and 1538 sites, 12 and 20 particles, and the three fillings.
We test 12 more on spheres with triangular faces made from an octahedron and an icosahedron.
In all 24 settings, a shell closes at $\Npart$ with the spin connection but not without it.
Cube-based spheres with as few as 56 sites behave in the same way.
For $\Npart=2$ at $\filling=1/3$ and $\Npart=6$ at $2/5$, however, the spin connection only turns $\Nphieff=-1$ into $+1$, and a shell closes at $\Npart$ with or without it (Appendix~\ref{app:checks}).
When the density is made self-consistent in the 24 settings, a shell still closes at $\Npart$ in each of them with the spin connection.
Without it, the density deforms more strongly, and in about half of the settings a shell then closes at $\Npart$ as well.
The lowest energy found, however, is always higher, the density less even, and the gap smaller than with the spin connection.
All levels shown here are single-particle levels of a mean field and do not establish a many-body ground state.

\subsection{Curvature acts where it sits}\label{sec:where}

\begin{figure}[t]
\includegraphics[width=\columnwidth]{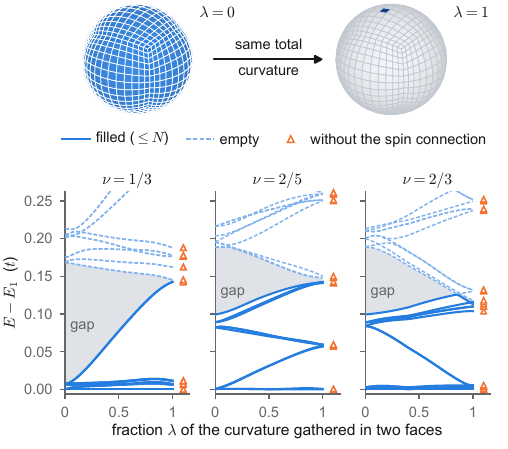}
\caption{Gathering the curvature in two faces hides the spin connection.
Top: curvature (blue) on the 866-site sphere, spread smoothly at $\gathfrac=0$ and gathered in two opposite faces, one of them visible, at $\gathfrac=1$.
Bottom: the levels of Fig.~\ref{fig:sphere} with the spin connection as $\gathfrac$ grows.
The total curvature stays at $2$.
The gap (shaded) between the filled levels (solid) and the empty levels (dashed) almost closes as $\gathfrac$ grows.
At $\gathfrac=1$ the levels stay the same without the spin connection (triangles, shifted to the right).}
\label{fig:flow}
\end{figure}

The closed shells above test only the total flux.
Two flux quanta spread evenly by hand would close them as well.
The spin connection also fixes where this flux sits, and that can change the mean field.
A whole unit of curvature on one face adds $\mpair$ whole flux quanta to the phase of this face, which a lattice fermion cannot see.
In discrete geometry, curvature is hidden from parallel transport in the same way~\cite{CDS2010}.
Figure~\ref{fig:flow} follows the levels on the 866-site sphere as the weights gather the curvature into two faces.
We mix metric weights with a second set of positive weights, which puts $\curv_f=1$ on two opposite faces and $\curv_f=0$ on all others.
The fraction $\gathfrac$ of the second set runs from zero to one while the total curvature stays at $2$.
At $\filling=1/3$, two levels leave the lowest shell and join the next one, and the gap above level $\Npart$ falls from $0.161\,t$ to $0.003\,t$.
The gap at $\filling=2/5$ and $2/3$ falls from $0.09\,t$ to less than $0.006\,t$.
At $\gathfrac=1$ every curvature is an integer, so dropping the spin connection leaves every level in place.
The shells survive some milder concentrations of the curvature, but not all (Appendix~\ref{app:checks}).

That a lattice fermion cannot see whole flux quanta also explains why the point-particle picture misses the spin connection.
In the marked attachment, which puts the flux of each charge in one face, every $\mpair\curv_f$ is an integer if $\mpair$ is even or if every face has an even number of sides.
Its mean field then responds to $\Nphi-2\mpair\Npart$, as if there were no curvature, and at uniform density no shell closes at $\Npart$ in the 12 settings of Table~\ref{tab:sphere} with the marks that we chose (Appendix~\ref{app:checks}).
The marked attachment describes the same electrons as the symmetric one.
If these electrons show the shift of the continuum, corrections to the mean field of the marked attachment have to make up for the missing flux $\mpair\Euler$.
Metric weights spread the curvature over the surface, so its effect appears already in the mean field.

\section{Summary and outlook}\label{sec:summary}

We have split the problem of lattice flux attachment into three layers and argued that only one of them, framing, is intrinsic to flux attachment.
Counting and symmetry restrict a single gauge field, because it has to carry the attached flux and record the charge at the same time.
We have constructed a two-field theory that separates these jobs and attaches an even number of flux quanta exactly and symmetrically on any lattice.
Framing stays, because a charge and its flux never sit at the same point of a lattice.
This displacement is more than a regularization.
A charge that turns can wind around its own flux, and the phase that compensates this winding is $\mpair$ times a lattice spin connection.
In the mean field the curvature of this connection acts on composite fermions like a magnetic field.
Spread smoothly over a sphere, this curvature supplies $2\mpair$ flux quanta, without which composite fermions at uniform density miss the filled Landau levels in our tests at $\filling=1/3$, $2/5$, and $2/3$.

On a flat lattice with metric weights the spin connection can be gauged away for hops along the bonds, so its effects on such hops have to be sought where a lattice is curved.
In crystals this happens at disclinations, and fractional Chern insulators are predicted to respond to such defects with fractionally quantized invariants~\cite{Kobayashi2025,ZhangBarkeshli2025}.
A composite-fermion account of these responses will have to rest on quantities that do not depend on the corner weights.
The mean field depends on these weights and the exact theory does not, so corrections to the mean field must remove this dependence from every electron observable.
We do not know how they do so.
We have tested the term $\mpair\Euler$ only in the mean field. Exact diagonalization on a small lattice sphere could go further.

\section*{Data availability}

The data that support the findings of this article are openly available~\cite{Zenodo}.

\section*{AI Use Disclosure}

The author directed Codex (version 26.1209.22210) with GPT-6.3 Astra (OpenAI) to write numerical code and check the derivations.
The author used a separate implementation to verify the energy gaps and matrix identities (Appendix~\ref{app:checks}) and takes full responsibility for this work.

\appendix

\section{Proofs of the theorems}\label{app:proofs}

\subsection{Theorem A}

An element $g$ of $\Gsym$ permutes the vertices by a matrix $\perm_0(g)$ and the faces by a matrix $\perm_2(g)$.
The Gauss law respects $\Gsym$ if
\begin{equation}
\kernel\,\perm_2(g)=\perm_0(g)\,\kernel\qquad\text{for all } g\in\Gsym ,
\label{eq:equiv}
\end{equation}
so that a rotation carries the flux of a face to the rotated face.
We leave out reflections, which reverse the flux but not the charge and therefore change the sign of $\csk$.
The inverse of $\kernel$ is a two-sided one, because every pattern of fluxes has to be fixed by the charges and every pattern of charges has to occur.

Let $g\in\Gsym$ be the identity or a rotation about a point $o$.
Locate each face by the mean position of its vertices, and let $\PV$ and $\PF$ project onto the vertices and the faces within a distance $\rho$ of $o$.
Both projectors commute with $g$.
Equation~\eqref{eq:equiv} and the cyclic property of the trace give $\operatorname{tr}[\perm_0(g)\kernel\PF\kernel^{-1}]=\operatorname{tr}[\perm_2(g)\PF]$, which is the number of faces in the disk that $g$ maps to themselves.
Hence
\begin{equation}
\begin{aligned}
\#\Fix_F(g)-\#\Fix_V(g)&=\operatorname{tr}\!\left[\perm_0(g)\Wmat\right],\\
\Wmat&=\kernel\PF\kernel^{-1}-\PV ,
\end{aligned}
\label{eq:trace}
\end{equation}
where $\Fix_V(g)$ and $\Fix_F(g)$ are the sets of vertices and faces in the disk that $g$ leaves in place.
Because $\kernel\kernel^{-1}=1$, the entry $\Wmat_{uv}$ is, up to a sign, the sum of $\kernel_{uf}(\kernel^{-1})_{fv}$ over the faces $f$ that lie across the rim of the disk from $u$.
Both matrices are local, so this entry vanishes or is exponentially small unless $u$ and $v$ lie close to the rim and close to each other.

Let $g$ be a rotation.
The trace adds up the entries of $\Wmat$ between each vertex and its image under $g$.
Near the rim the image is a distance proportional to $\rho$ away, so the right side of Eq.~\eqref{eq:trace} tends to zero as $\rho$ grows.
The rotation leaves only the point $o$ in place, so the left side does not depend on $\rho$ and must vanish.
The rotation thus fixes as many faces as vertices.
A face that $g$ maps to itself has $o$ in its interior, so $o$ cannot also be a vertex.
Because the two numbers are equal, neither a vertex nor a face is left in place.

Let $g$ be the identity.
The left side is then the number of faces minus the number of vertices in the disk, and the right side is at most proportional to $\rho$, because only the rim contributes.
Both numbers grow as $\rho^2$, so vertices and faces have the same density, and a unit cell holds equal numbers of them.
Counting is thus Eq.~\eqref{eq:trace} for the identity, and symmetry is Eq.~\eqref{eq:trace} for rotations.

\subsection{Theorem B}

Let $\region$ have $V_i$ interior vertices, $E_i$ interior edges, $E_b$ boundary edges, and $F$ faces.
An interior vertex has all its corners in $\region$ and contributes one to the sum of weights, and a boundary vertex $x$ contributes $\weight_L(x)$.
An interior edge belongs to two faces, a boundary edge to one, so
\begin{align}
\sum_{f\in\region}\curv_f&=V_i+\sum_{x\in\partial\region}\weight_L(x)-E_i-\frac{E_b}{2}+F\nonumber\\
&=1+\sum_{x\in\partial\region}\left[\weight_L(x)-\tfrac12\right] ,
\label{eq:gbproof}
\end{align}
where we used Euler's formula for a disk, $V_i-E_i+F=1$, and the fact that the boundary has as many vertices as edges.
Equation~\eqref{eq:loop} and the integer $\mpair$ give Eq.~\eqref{eq:gb}.
On a closed surface with $V$ vertices, $E$ edges, and $F$ faces the same count gives $V-E+F=\Euler$.

\subsection{Removing the compensating phase}

A redefinition of the fermion phases leaves every loop sum unchanged, so by Theorem~B it can remove $\hop$ from all hops along the edges only if every $\mpair\curv_f$ is an integer.
For the converse on a simply connected region, choose a spanning tree of the lattice and adjust the fermion phases outward along the tree until $\hop$ vanishes on all its edges.
Every other edge closes a loop with the tree.
The sum around this loop is an integer, so $\hop$ vanishes modulo one on that edge too.
On a surface with handles the sums around the handles must be integers as well.
With metric weights on a flat torus they are, because the turns along such a loop cancel.

\section{The two-field map}\label{app:map}

\subsection{Moving flux along with charge}

The mesh of Sec.~\ref{sec:exact} also has vertices at the edge midpoints and face centers, which carry no charge.
For each of them we mark any triangle that touches it and give the triangles around it equal weights that sum to one.
These weights drop out of the hops, because $\Dmat b-s$ vanishes there on physical states.
Let the matrix $r$ have a single $1$ in each column $v$, in the row of the marked triangle $r(v)$.
At a vertex $v$ of the mesh, list the edges $e_1,\ldots,e_z$ counterclockwise, starting after the mark, let $d_i=\Dmat_{ve_i}$, and write $\mathbf e_e$ for the unit column of edge $e$.
The matrix
\begin{equation}
\Rmat=-1-\sum_{v}\sum_{i<k}d_id_k\,\mathbf e_{e_i}\mathbf e_{e_k}^{\mathsf T}
\label{eq:Rdef}
\end{equation}
is local, has integer entries, and satisfies
\begin{equation}
\Bmat\Rmat=-r\Dmat,\quad \Rmat+\Rmat^{\mathsf T}=-\Dmat^{\mathsf T}\Dmat,\quad \Bmat\Rmat^{\mathsf T}=r\Dmat .
\label{eq:Rid}
\end{equation}
By the first identity $\Rmat\jpath$ moves flux from mark to mark while the path $\jpath$ moves charge from vertex to vertex, and the third gives the flux in Eq.~\eqref{eq:flux}.
The antisymmetric part of $\Rmat$ is, up to a sign, the rule by which Sun, Kumar, and Fradkin define the matrix $\edgek$ of the dual graph in their Eqs.~(6.6) and (6.7)~\cite{SKF2015}.
In their single-field theory this matrix must be invertible, and the pairing of vertices with faces makes it so~\cite{SKF2015}.
Here $\Rmat$ does not have to be invertible, so no pairing is needed.

To prove Eq.~\eqref{eq:Rid}, let $f_i$ be the triangle between $e_i$ and $e_{i+1}$ at $v$, with $f_0=f_z=r(v)$.
The column of $\Bmat$ that belongs to $e_i$ contains the triangle to the left of the edge with sign $+1$ and the triangle to its right with sign $-1$.
Seen from $v$ this means $\Bmat(d_i\mathbf e_{e_i})=\mathbf e_{f_{i-1}}-\mathbf e_{f_i}$, whichever way the edge points.
At the boundary of a finite patch a missing triangle counts as the zero column.
Consider now an edge $e$ from $u$ to $v$ that is ray $k$ at $u$ and ray $l$ at $v$.
Its column in Eq.~\eqref{eq:Rdef} is $-\mathbf e_e$ plus the partial sum of $d_i\mathbf e_{e_i}$ over $i<k$ at $u$, minus the partial sum over $i<l$ at $v$.
Under $\Bmat$ the partial sums telescope to $\mathbf e_{r(u)}-\mathbf e_{\mathrm{right}}$ and $\mathbf e_{r(v)}-\mathbf e_{\mathrm{left}}$, where ``left'' and ``right'' are the triangles next to $e$.
These two triangles cancel against $-\Bmat\mathbf e_e$, and $\mathbf e_{r(u)}-\mathbf e_{r(v)}$ is left, which is the first identity.
Each pair $i\neq k$ of rays at a vertex contributes $-d_id_k$ to $\Rmat+\Rmat^{\mathsf T}$, and each diagonal entry is $-2$, which gives the second identity.
The third follows from the first two with $\Bmat\Dmat^{\mathsf T}=0$.

\subsection{Shared flux}

A corner of a lattice face consists of two triangles, which share its weight equally.
Any other division gives the same loop sums for hops along the edges of the lattice.
Let $\weight_i$ be the weight of $f_i$ and $\heading_i=\sum_{l<i}\weight_l$ the heading of $e_i$.
Then $\Bmat\Hmat\mathbf e_v=\sum_i\heading_i(\mathbf e_{f_{i-1}}-\mathbf e_{f_i})=\sum_i\weight_i\mathbf e_{f_i}-\mathbf e_{r(v)}$, which is $\Bmat\Hmat=\rbar-r$ and gives the flux in Eq.~\eqref{eq:astar}.
From $[b_e,\abare_{e'}]=(i/2\pi)\delta_{ee'}$ one finds Eq.~\eqref{eq:Rstar} with
\begin{equation}
\Rstar=\Rmat+\Dmat^{\mathsf T}\Hmat^{\mathsf T}-\Hmat\Dmat+\tfrac12\Dmat^{\mathsf T}\Dmat .
\label{eq:Rstardef}
\end{equation}
For rays $i<k$ at $v$ the entry is $d_id_k(\heading_k-\heading_i-1/2)$, and for $i>k$ it is $d_id_k(\heading_k-\heading_i+1/2)$.
Both are $d_id_k$ times the weight swept counterclockwise from $e_i$ to $e_k$ minus one half, so the marks drop out.

\subsection{Hops}

For any path the hop operator is $U(\jpath)=e^{-2\pi i\jpath^{\mathsf T}\abare}\,e^{-2\pi i\mpair(\Rmat\jpath)^{\mathsf T}b}$.
All such factors commute, because $\jpath$ and $\mpair\Rmat\jpath$ are integer columns, so $U(\jpath)U(\jpath')=U(\jpath+\jpath')$.
Combining the exponentials with $e^Ae^B=e^{A+B+[A,B]/2}$ gives the prefactor $e^{i\pi\mpair\jpath^{\mathsf T}\Rmat\jpath}$, and $\jpath^{\mathsf T}\Rmat\jpath=-\|\Dmat\jpath\|^2/2$ by the second identity in Eq.~\eqref{eq:Rid}.
For a hop between different vertices $\|\Dmat\jpath\|^2=2$, which is Eq.~\eqref{eq:Uhop}.

Now insert $\astat=\astar-2\mpair\Hmat(\Dmat b-s)$ and move $\Dmat b-s$ to the right, where it acts on the incoming state as the occupation $\nch_-$ before the hop.
With $[\jpath^{\mathsf T}\astar,\Dmat b-s]=-(i/2\pi)\Dmat\jpath$ and $\nch_+=\nch_-+\Dmat\jpath$ after the hop this gives
\begin{equation}
U(\jpath)=e^{-2\pi i\,\jpath^{\mathsf T}\astar}\,
e^{2\pi i\mpair[\jpath^{\mathsf T}\Hmat(\nch_-+\nch_+)-\|\Dmat\jpath\|^2/4]} .
\label{eq:Ushared}
\end{equation}
Column $u$ of $\Hmat$ is nonzero only on the rays at $u$, where the path has $\jpath_e\Dmat_{ue}=-1$ on its first edge, and similarly $+1$ on its last edge at $v$.
With $\nch_-+\nch_+$ equal to one at both ends and zero in between, Eq.~\eqref{eq:hop} follows for every path that does not return to its end points.
If the path passes an occupied vertex $x$, the exponent contains $2\mpair[\heading_x(\mathrm{in})-\heading_x(\mathrm{out})]$ in addition, which is $2\mpair\weight_L(x)$ modulo one and accounts for the flux of the particle at $x$.
Each particle in another orbital of $u$ adds $-2\mpair\heading_u(\mathrm{out})$, and each one at $v$ adds $2\mpair\heading_v(\mathrm{in})$.
The factor with $\astar$ in Eq.~\eqref{eq:Ushared} must stay in one exponential, because splitting the path into single edges adds phases from Eq.~\eqref{eq:Rstar}.

The split in Eq.~\eqref{eq:hop} is not unique even at fixed corner weights.
If we add $\Dmat^{\mathsf T}\Xmat(\Dmat b-s)$ to $\astar$, with a local real antisymmetric matrix $\Xmat$, its flux and $U(\jpath)$ stay the same, but the phase $\hop$ of a single particle grows by $\Xmat_{vu}$.
This moves curvature from face to face and keeps its sum over a closed surface.

\subsection{Physical states}\label{app:isometry}

We take a finite mesh that covers a closed surface or a finite patch.
Shifting $b$ by an integer column $\jpath$ and $s$ by $\Dmat\jpath$ changes nothing physical, and neither does shifting $\abare$ by an integer column $w$ and $\tau$ by $\Bmat w$.
These shifts are generated by the unitary operators
\begin{equation}
\mathcal L_s(\jpath)=e^{-2\pi i\,\jpath^{\mathsf T}\abare}\,S^{\Dmat\jpath},\qquad
\mathcal L_\tau(w)=e^{2\pi i\,w^{\mathsf T}b}\,T^{\Bmat w},
\label{eq:shifts}
\end{equation}
where $S^{d}$ and $T^{d}$ raise $s$ and $\tau$ by the integer column $d$.
The operators in Eq.~\eqref{eq:shifts} commute with one another, because $\jpath^{\mathsf T}w$ is an integer.
They also commute with both sides of the Gauss laws, and the left sides of the two laws commute with each other because $\Dmat\Bmat^{\mathsf T}=0$.
Physical states have $\mathcal L_s=\mathcal L_\tau=1$ for every integer column, including closed paths around the handles, and obey Eq.~\eqref{eq:twogauss}.
Because the spectrum of these operators is continuous, the physical states are not normalizable in the original space.
They lie in the fiber at eigenvalue one in the joint spectral decomposition of $\mathcal L_s$ and $\mathcal L_\tau$, where the Gauss laws select them.

Fourier transform $\tau$ to angles $\vartheta$ on the triangles, so that $T^{d}$ becomes $e^{2\pi i d^{\mathsf T}\vartheta}$ and $\tau$ becomes $-(i/2\pi)\partial_\vartheta$.
Split $b+\Bmat^{\mathsf T}\vartheta=z+y$ into an integer column $z$ and a remainder $y$ with entries in $[-1/2,1/2)$, and let $\bar s=s-\Dmat z$.
In these variables $\mathcal L_\tau(w)=e^{2\pi i w^{\mathsf T}y}$, and $\mathcal L_s(\jpath)$ shifts $z$ by $\jpath$ and leaves $\bar s$, $\vartheta$, and $y$ unchanged.
Eigenvalue one therefore means $y=0$ and a wave function that does not depend on $z$.
What remains is a function of $\bar s$ and $\vartheta$ with the norm $\sum_{\bar s}\int d\vartheta\,|\psi|^2$.
It is periodic in $\vartheta$, because an integer shift of $\vartheta$ changes $z$ but not $\bar s$.
At fixed $b$ the derivative with respect to $\vartheta$ also acts through $y$, and this part cancels $\Bmat\abare$, so that on the fiber
\begin{equation}
\Dmat b-s=-\bar s,\qquad \Bmat\abare-\tau=-\bar\tau,\qquad \bar\tau=-\frac{i}{2\pi}\partial_\vartheta .
\label{eq:fiber}
\end{equation}
The Gauss laws fix both integers.
For each occupation $\nch$ of the orbitals there is exactly one physical state,
\begin{equation}
|\nch\rangle\mapsto|\nch\rangle_f\otimes|\bar s=-\nch\rangle\otimes|\bar\tau=-\mpair\,r\,\nch\rangle ,
\label{eq:isometry}
\end{equation}
and these normalized, mutually orthogonal states span the physical space.
The fermions $f$ commute with the gauge fields and keep the ordering of the electron orbitals.
Here $\nch$ in $|\nch\rangle$ and $|\nch\rangle_f$ stands for the occupations of all orbitals, and elsewhere for their sums on each vertex.

On the fiber Eq.~\eqref{eq:shifts} gives $e^{-2\pi i\jpath^{\mathsf T}\abare}=S^{-\Dmat\jpath}$ and $e^{2\pi iw^{\mathsf T}b}=T^{-\Bmat w}$.
With $w=-\mpair\Rmat\jpath$ and the first identity in Eq.~\eqref{eq:Rid} the hop operator becomes $U(\jpath)=S^{-\Dmat\jpath}T^{-\mpair r\Dmat\jpath}$.
It changes the integer labels in Eq.~\eqref{eq:isometry} exactly as the hop changes the occupations, and it equals one when $\Dmat\jpath=0$.
Single electron operators become
\begin{equation}
c^\dagger_v\mapsto f^\dagger_v\,S^{-\mathbf e_v}\,T^{-\mpair r\mathbf e_v} ,
\label{eq:endpoint}
\end{equation}
which obey the canonical anticommutation relations, commute with Eq.~\eqref{eq:shifts}, and preserve the Gauss laws.
Any product of electron operators can be translated factor by factor, and its matrix elements between the states of Eq.~\eqref{eq:isometry} are those of the original electrons.

\section{Numerical details}\label{app:checks}

The numerical calculations used code generated by Codex.
The data package~\cite{Zenodo} contains the scripts, the figure data, and a record of each run.
The pass criteria of each run were written down before the run, and its record states which results were already known and where a criterion had been changed after a failed run.
A second code was written from the text of a draft alone, without access to the first.
It reproduces the 24 gaps of Table~\ref{tab:sphere} to within $10^{-6}\,t$, the results on the triangulated spheres, and the matrix identities of Appendix~\ref{app:map}.

\subsection{Compensating phase and curvature}

A code written separately from the one that implements Eq.~\eqref{eq:Ushared} tests Eq.~\eqref{eq:gb} exactly in rational arithmetic, with equal and random weights and $\mpair=1,\ldots,5$.
It covers every face and random disks on five closed surfaces of sphere topology and on two tori, and the two codes agree on 504 loop sums with equal weights.

\begin{table}[t]
\caption{Effective flux $\Nphieff$ and gap above level $\Npart$, $E_{\Npart+1}-E_{\Npart}$ in units of $t$, for cube-based lattice spheres at $\mpair=1$ with metric weights, in the mean field with and without the spin connection.
Without it $\Nphieff$ lacks the term $\mpair\Euler$.}
\label{tab:sphere}
\begin{ruledtabular}
\begin{tabular}{ccccccc}
 & & & \multicolumn{2}{c}{with} & \multicolumn{2}{c}{without}\\
sites & $\Npart$ & $\filling$ & $\Nphieff$ & gap & $\Nphieff$ & gap\\
\hline
866 & 12 & 1/3 & 11 & 0.1610 & 9 & 0.0000\\
866 & 12 & 2/5 & 4 & 0.0891 & 2 & 0.0050\\
866 & 12 & 2/3 & $-4$ & 0.0896 & $-6$ & 0.0000\\
866 & 20 & 1/3 & 19 & 0.2550 & 17 & 0.0000\\
866 & 20 & 2/5 & 8 & 0.1268 & 6 & 0.0000\\
866 & 20 & 2/3 & $-8$ & 0.1177 & $-10$ & 0.0078\\
1538 & 12 & 1/3 & 11 & 0.0917 & 9 & 0.0000\\
1538 & 12 & 2/5 & 4 & 0.0503 & 2 & 0.0029\\
1538 & 12 & 2/3 & $-4$ & 0.0507 & $-6$ & 0.0000\\
1538 & 20 & 1/3 & 19 & 0.1464 & 17 & 0.0000\\
1538 & 20 & 2/5 & 8 & 0.0729 & 6 & 0.0000\\
1538 & 20 & 2/3 & $-8$ & 0.0674 & $-10$ & 0.0045\\
\end{tabular}
\end{ruledtabular}
\end{table}

\subsection{Lattice spheres}

The faces of a cube are divided evenly and projected radially onto the unit sphere, and corner angles are measured between the straight edges that join the vertices.
The density is fixed at the same value on every vertex.
We say that a shell closes at $\Npart$ if the gap above level $\Npart$ is the largest among the gaps above levels $\Npart/2,\ldots,3\Npart/2-1$.
In all 12 settings of Table~\ref{tab:sphere} a shell closes at $\Npart$ with the spin connection, for metric and for equal weights.
In none of them does it close without the spin connection or in the marked attachment, where each vertex marks the face that our code lists first.
Other marks spread the attached flux differently and can close a shell, as one choice does at $\filling=1/3$ on the 866-site sphere.
The face phases, reduced to values between $-1/2$ and $1/2$, stay below $1/4$ in modulus and add up to $\Nphi-2\mpair\Npart+2\mpair$ with the spin connection and to $\Nphi-2\mpair\Npart$ without it and in the marked attachment.
For the metric weights, with and without the spin connection, the two lowest shells have $|\Nphieff|+1$ and $|\Nphieff|+3$ levels, which means that the gaps that separate the shells exceed all gaps inside them.
These criteria were fixed after the spectra for 866 sites and $\Npart=12$ had been seen and before the other settings were computed.
The comparison with and without the compensating phase needs settings in which it changes $|\Nphieff|$.
At $\mpair=1$ it only turns $-1$ into $+1$ for $\Npart=2$ at $\filling=1/3$, $6$ at $2/5$, and $12$ at $3/7$.
On both spheres of Table~\ref{tab:sphere} a shell then closes at $\Npart$ either way.

\subsection{Other meshes and weights}

Spheres with triangular faces were projected from an octahedron (786 sites) and an icosahedron (812 sites).
With the phase a shell closes at $\Npart=12$ and $20$ for all three fillings, with gaps between $0.15\,t$ and $0.48\,t$, and without it none does.
On eight coarser cube-based spheres with 56 to 602 sites a shell also closes at $\Npart$ only with the phase, for both particle numbers and all three fillings.
The faces of a sphere projected from a tetrahedron (802 sites) differ in area by up to a factor of 23.
There, with equal hopping and equal external flux per face, a shell closes at $\Npart$ only for $\filling=1/3$.
With hopping from the cotangent Laplacian of the mesh~\cite{PinkallPolthier1993}, normalized by the vertex areas, and with external flux and density proportional to the area, a shell closes for all three fillings with the phase and for none without it.

On the 866-site sphere with $\Npart=12$ we also tried weights that concentrate the curvature.
Equal weights place it on the 24 faces that touch the eight corners of the cube, with $\curv_f=1/12$ each.
At $\filling=1/(2\mpair+1)$ they give gaps of $0.117\,t$, $0.075\,t$, $0.039\,t$, and $0.006\,t$ for $\mpair=1$ to $4$, against $0.161\,t$ to $0.168\,t$ for metric weights, and for $\mpair=3$ and $4$ the shell no longer closes.
Curvature spread evenly over one hemisphere leaves every face phase small and $\Nphieff$ unchanged, yet at $\mpair=1$ only the shell at $\filling=1/3$ survives.

The second set of weights in Sec.~\ref{sec:where} is positive, with no corner weight below $1/6$, and the two faces where it puts $\curv_f=1$ lie next to the centers of opposite cube faces.
Along the interpolation in $\gathfrac$ the attached flux also changes, but by less than $0.03$ flux quanta per face, and this change alone leaves all three shells closed.
At $\gathfrac=1$ the phase changes no level by more than $4\times10^{-14}\,t$.

\subsection{Self-consistent density}

In a self-consistent mean field the flux follows the density of the composite fermions.
We minimized the energy of Slater determinants in the flux that their own density attaches, with metric weights, in the 24 settings of Sec.~\ref{sec:spheres}.
At the minima reported here the orbitals are the lowest $\Npart$ levels of the mean-field Hamiltonian with an additional potential on each vertex, because the flux attached there acts on the currents of the particles.
With the phase, the minimization from uniform density always ends in a closed shell.
Of 576 starts from random combinations of low levels at uniform density, 556 lead to the same energy within $10^{-6}\,t$ and the others to higher energies.
On the 866-site sphere with $\Npart=12$ the gaps above level $\Npart$ are $0.160\,t$, $0.089\,t$, and $0.088\,t$ at $\filling=1/3$, $2/5$, and $2/3$, and the density stays between $0.48$ and $1.07$ of its mean.
Without the phase the shell at level $\Npart$ is open at uniform density, and the density deforms to lower the energy.
Even so, the lowest energy found from at least 97 starts stays above the one with the phase, by $0.01\,t$ to $0.19\,t$.
In every setting the density also deviates more from its mean (root mean square), and the gap above level $\Npart$ is smaller.
In 13 of the 24 settings, all at $\filling=1/3$ and $2/5$, a shell nevertheless closes at $\Npart$.


\begin{thebibliography}{44}\makeatletter
\providecommand \@ifxundefined [1]{\@ifx{#1\undefined}
}\providecommand \@ifnum [1]{\ifnum #1\expandafter \@firstoftwo
 \else \expandafter \@secondoftwo
 \fi
}\providecommand \@ifx [1]{\ifx #1\expandafter \@firstoftwo
 \else \expandafter \@secondoftwo
 \fi
}\providecommand \natexlab [1]{#1}\providecommand \enquote  [1]{``#1''}\providecommand \bibnamefont  [1]{#1}\providecommand \bibfnamefont [1]{#1}\providecommand \citenamefont [1]{#1}\providecommand \href@noop [0]{\@secondoftwo}\providecommand \href [0]{\begingroup \@sanitize@url \@href}\providecommand \@href[1]{\@@startlink{#1}\@@href}\providecommand \@@href[1]{\endgroup#1\@@endlink}\providecommand \@sanitize@url [0]{\catcode `\\12\catcode `\$12\catcode
  `\&12\catcode `\#12\catcode `\^12\catcode `\_12\catcode `\%12\relax}\providecommand \@@startlink[1]{}\providecommand \@@endlink[0]{}\providecommand \url  [0]{\begingroup\@sanitize@url \@url }\providecommand \@url [1]{\endgroup\@href {#1}{\urlprefix }}\providecommand \urlprefix  [0]{URL }\providecommand \Eprint [0]{\href }\providecommand \doibase [0]{https://doi.org/}\providecommand \selectlanguage [0]{\@gobble}\providecommand \bibinfo  [0]{\@secondoftwo}\providecommand \bibfield  [0]{\@secondoftwo}\providecommand \translation [1]{[#1]}\providecommand \BibitemOpen [0]{}\providecommand \bibitemStop [0]{}\providecommand \bibitemNoStop [0]{.\EOS\space}\providecommand \EOS [0]{\spacefactor3000\relax}\providecommand \BibitemShut  [1]{\csname bibitem#1\endcsname}\let\auto@bib@innerbib\@empty
\bibitem [{\citenamefont {Jain}(1989)}]{Jain1989}\BibitemOpen
  \bibfield  {author} {\bibinfo {author} {\bibfnamefont {J.~K.}\ \bibnamefont
  {Jain}},\ }\bibfield  {title} {\bibinfo {title} {Composite-fermion approach
  for the fractional quantum {Hall} effect},\ }\href
  {https://doi.org/10.1103/PhysRevLett.63.199} {\bibfield  {journal} {\bibinfo
  {journal} {Phys. Rev. Lett.}\ }\textbf {\bibinfo {volume} {63}},\ \bibinfo
  {pages} {199} (\bibinfo {year} {1989})}\BibitemShut {NoStop}\bibitem [{\citenamefont {Lopez}\ and\ \citenamefont
  {Fradkin}(1991)}]{LopezFradkin1991}\BibitemOpen
  \bibfield  {author} {\bibinfo {author} {\bibfnamefont {A.}~\bibnamefont
  {Lopez}}\ and\ \bibinfo {author} {\bibfnamefont {E.}~\bibnamefont
  {Fradkin}},\ }\bibfield  {title} {\bibinfo {title} {Fractional quantum {Hall}
  effect and {Chern-Simons} gauge theories},\ }\href
  {https://doi.org/10.1103/PhysRevB.44.5246} {\bibfield  {journal} {\bibinfo
  {journal} {Phys. Rev. B}\ }\textbf {\bibinfo {volume} {44}},\ \bibinfo
  {pages} {5246} (\bibinfo {year} {1991})}\BibitemShut {NoStop}\bibitem [{\citenamefont {Halperin}\ \emph {et~al.}(1993)\citenamefont
  {Halperin}, \citenamefont {Lee},\ and\ \citenamefont {Read}}]{HLR1993}\BibitemOpen
  \bibfield  {author} {\bibinfo {author} {\bibfnamefont {B.~I.}\ \bibnamefont
  {Halperin}}, \bibinfo {author} {\bibfnamefont {P.~A.}\ \bibnamefont {Lee}},\
  and\ \bibinfo {author} {\bibfnamefont {N.}~\bibnamefont {Read}},\ }\bibfield
  {title} {\bibinfo {title} {Theory of the half-filled {Landau} level},\ }\href
  {https://doi.org/10.1103/PhysRevB.47.7312} {\bibfield  {journal} {\bibinfo
  {journal} {Phys. Rev. B}\ }\textbf {\bibinfo {volume} {47}},\ \bibinfo
  {pages} {7312} (\bibinfo {year} {1993})}\BibitemShut {NoStop}\bibitem [{\citenamefont {Neupert}\ \emph {et~al.}(2011)\citenamefont
  {Neupert}, \citenamefont {Santos}, \citenamefont {Chamon},\ and\
  \citenamefont {Mudry}}]{Neupert2011}\BibitemOpen
  \bibfield  {author} {\bibinfo {author} {\bibfnamefont {T.}~\bibnamefont
  {Neupert}}, \bibinfo {author} {\bibfnamefont {L.}~\bibnamefont {Santos}},
  \bibinfo {author} {\bibfnamefont {C.}~\bibnamefont {Chamon}},\ and\ \bibinfo
  {author} {\bibfnamefont {C.}~\bibnamefont {Mudry}},\ }\bibfield  {title}
  {\bibinfo {title} {Fractional quantum {Hall} states at zero magnetic field},\
  }\href {https://doi.org/10.1103/PhysRevLett.106.236804} {\bibfield  {journal}
  {\bibinfo  {journal} {Phys. Rev. Lett.}\ }\textbf {\bibinfo {volume} {106}},\
  \bibinfo {pages} {236804} (\bibinfo {year} {2011})}\BibitemShut {NoStop}\bibitem [{\citenamefont {Sheng}\ \emph {et~al.}(2011)\citenamefont {Sheng},
  \citenamefont {Gu}, \citenamefont {Sun},\ and\ \citenamefont
  {Sheng}}]{Sheng2011}\BibitemOpen
  \bibfield  {author} {\bibinfo {author} {\bibfnamefont {D.~N.}\ \bibnamefont
  {Sheng}}, \bibinfo {author} {\bibfnamefont {Z.-C.}\ \bibnamefont {Gu}},
  \bibinfo {author} {\bibfnamefont {K.}~\bibnamefont {Sun}},\ and\ \bibinfo
  {author} {\bibfnamefont {L.}~\bibnamefont {Sheng}},\ }\bibfield  {title}
  {\bibinfo {title} {Fractional quantum {Hall} effect in the absence of
  {Landau} levels},\ }\href {https://doi.org/10.1038/ncomms1380} {\bibfield
  {journal} {\bibinfo  {journal} {Nat. Commun.}\ }\textbf {\bibinfo {volume}
  {2}},\ \bibinfo {pages} {389} (\bibinfo {year} {2011})}\BibitemShut {NoStop}\bibitem [{\citenamefont {Regnault}\ and\ \citenamefont
  {Bernevig}(2011)}]{Regnault2011}\BibitemOpen
  \bibfield  {author} {\bibinfo {author} {\bibfnamefont {N.}~\bibnamefont
  {Regnault}}\ and\ \bibinfo {author} {\bibfnamefont {B.~A.}\ \bibnamefont
  {Bernevig}},\ }\bibfield  {title} {\bibinfo {title} {Fractional {Chern}
  insulator},\ }\href {https://doi.org/10.1103/PhysRevX.1.021014} {\bibfield
  {journal} {\bibinfo  {journal} {Phys. Rev. X}\ }\textbf {\bibinfo {volume}
  {1}},\ \bibinfo {pages} {021014} (\bibinfo {year} {2011})}\BibitemShut
  {NoStop}\bibitem [{\citenamefont {Kol}\ and\ \citenamefont {Read}(1993)}]{KolRead1993}\BibitemOpen
  \bibfield  {author} {\bibinfo {author} {\bibfnamefont {A.}~\bibnamefont
  {Kol}}\ and\ \bibinfo {author} {\bibfnamefont {N.}~\bibnamefont {Read}},\
  }\bibfield  {title} {\bibinfo {title} {Fractional quantum {Hall} effect in a
  periodic potential},\ }\href {https://doi.org/10.1103/PhysRevB.48.8890}
  {\bibfield  {journal} {\bibinfo  {journal} {Phys. Rev. B}\ }\textbf {\bibinfo
  {volume} {48}},\ \bibinfo {pages} {8890} (\bibinfo {year}
  {1993})}\BibitemShut {NoStop}\bibitem [{\citenamefont {M{\"o}ller}\ and\ \citenamefont
  {Cooper}(2009)}]{MollerCooper2009}\BibitemOpen
  \bibfield  {author} {\bibinfo {author} {\bibfnamefont {G.}~\bibnamefont
  {M{\"o}ller}}\ and\ \bibinfo {author} {\bibfnamefont {N.~R.}\ \bibnamefont
  {Cooper}},\ }\bibfield  {title} {\bibinfo {title} {Composite fermion theory
  for bosonic quantum {Hall} states on lattices},\ }\href
  {https://doi.org/10.1103/PhysRevLett.103.105303} {\bibfield  {journal}
  {\bibinfo  {journal} {Phys. Rev. Lett.}\ }\textbf {\bibinfo {volume} {103}},\
  \bibinfo {pages} {105303} (\bibinfo {year} {2009})}\BibitemShut {NoStop}\bibitem [{\citenamefont {Murthy}\ and\ \citenamefont
  {Shankar}(2012)}]{MurthyShankar2012}\BibitemOpen
  \bibfield  {author} {\bibinfo {author} {\bibfnamefont {G.}~\bibnamefont
  {Murthy}}\ and\ \bibinfo {author} {\bibfnamefont {R.}~\bibnamefont
  {Shankar}},\ }\bibfield  {title} {\bibinfo {title} {{Hamiltonian} theory of
  fractionally filled {Chern} bands},\ }\href
  {https://doi.org/10.1103/PhysRevB.86.195146} {\bibfield  {journal} {\bibinfo
  {journal} {Phys. Rev. B}\ }\textbf {\bibinfo {volume} {86}},\ \bibinfo
  {pages} {195146} (\bibinfo {year} {2012})}\BibitemShut {NoStop}\bibitem [{\citenamefont {Sohal}\ \emph {et~al.}(2018)\citenamefont {Sohal},
  \citenamefont {Santos},\ and\ \citenamefont {Fradkin}}]{SSF2018}\BibitemOpen
  \bibfield  {author} {\bibinfo {author} {\bibfnamefont {R.}~\bibnamefont
  {Sohal}}, \bibinfo {author} {\bibfnamefont {L.~H.}\ \bibnamefont {Santos}},\
  and\ \bibinfo {author} {\bibfnamefont {E.}~\bibnamefont {Fradkin}},\
  }\bibfield  {title} {\bibinfo {title} {{Chern-Simons} composite fermion
  theory of fractional {Chern} insulators},\ }\href
  {https://doi.org/10.1103/PhysRevB.97.125131} {\bibfield  {journal} {\bibinfo
  {journal} {Phys. Rev. B}\ }\textbf {\bibinfo {volume} {97}},\ \bibinfo
  {pages} {125131} (\bibinfo {year} {2018})},\ \Eprint
  {https://arxiv.org/abs/1707.06118} {arXiv:1707.06118 [cond-mat.str-el]}
  \BibitemShut {NoStop}\bibitem [{\citenamefont {Fradkin}(1989)}]{Fradkin1989}\BibitemOpen
  \bibfield  {author} {\bibinfo {author} {\bibfnamefont {E.}~\bibnamefont
  {Fradkin}},\ }\bibfield  {title} {\bibinfo {title} {{Jordan-Wigner}
  transformation for quantum-spin systems in two dimensions and fractional
  statistics},\ }\href {https://doi.org/10.1103/PhysRevLett.63.322} {\bibfield
  {journal} {\bibinfo  {journal} {Phys. Rev. Lett.}\ }\textbf {\bibinfo
  {volume} {63}},\ \bibinfo {pages} {322} (\bibinfo {year} {1989})}\BibitemShut
  {NoStop}\bibitem [{\citenamefont {Eliezer}\ and\ \citenamefont
  {Semenoff}(1992{\natexlab{a}})}]{ES1992a}\BibitemOpen
  \bibfield  {author} {\bibinfo {author} {\bibfnamefont {D.}~\bibnamefont
  {Eliezer}}\ and\ \bibinfo {author} {\bibfnamefont {G.~W.}\ \bibnamefont
  {Semenoff}},\ }\bibfield  {title} {\bibinfo {title} {Intersection forms and
  the geometry of lattice {Chern-Simons} theory},\ }\href
  {https://doi.org/10.1016/0370-2693(92)90168-4} {\bibfield  {journal}
  {\bibinfo  {journal} {Phys. Lett. B}\ }\textbf {\bibinfo {volume} {286}},\
  \bibinfo {pages} {118} (\bibinfo {year} {1992}{\natexlab{a}})},\ \Eprint
  {https://arxiv.org/abs/hep-th/9204048} {arXiv:hep-th/9204048} \BibitemShut
  {NoStop}\bibitem [{\citenamefont {Eliezer}\ and\ \citenamefont
  {Semenoff}(1992{\natexlab{b}})}]{ES1992b}\BibitemOpen
  \bibfield  {author} {\bibinfo {author} {\bibfnamefont {D.}~\bibnamefont
  {Eliezer}}\ and\ \bibinfo {author} {\bibfnamefont {G.~W.}\ \bibnamefont
  {Semenoff}},\ }\bibfield  {title} {\bibinfo {title} {Anyonization of lattice
  {Chern-Simons} theory},\ }\href
  {https://doi.org/10.1016/0003-4916(92)90339-N} {\bibfield  {journal}
  {\bibinfo  {journal} {Ann. Phys. (N.Y.)}\ }\textbf {\bibinfo {volume}
  {217}},\ \bibinfo {pages} {66} (\bibinfo {year}
  {1992}{\natexlab{b}})}\BibitemShut {NoStop}\bibitem [{\citenamefont {Kumar}\ \emph {et~al.}(2014)\citenamefont {Kumar},
  \citenamefont {Sun},\ and\ \citenamefont {Fradkin}}]{KSF2014}\BibitemOpen
  \bibfield  {author} {\bibinfo {author} {\bibfnamefont {K.}~\bibnamefont
  {Kumar}}, \bibinfo {author} {\bibfnamefont {K.}~\bibnamefont {Sun}},\ and\
  \bibinfo {author} {\bibfnamefont {E.}~\bibnamefont {Fradkin}},\ }\bibfield
  {title} {\bibinfo {title} {{Chern-Simons} theory of magnetization plateaus of
  the spin-$\frac{1}{2}$ quantum {XXZ} {Heisenberg} model on the kagome
  lattice},\ }\href {https://doi.org/10.1103/PhysRevB.90.174409} {\bibfield
  {journal} {\bibinfo  {journal} {Phys. Rev. B}\ }\textbf {\bibinfo {volume}
  {90}},\ \bibinfo {pages} {174409} (\bibinfo {year} {2014})},\ \Eprint
  {https://arxiv.org/abs/1409.2171} {arXiv:1409.2171 [cond-mat.str-el]}
  \BibitemShut {NoStop}\bibitem [{\citenamefont {Sun}\ \emph {et~al.}(2015)\citenamefont {Sun},
  \citenamefont {Kumar},\ and\ \citenamefont {Fradkin}}]{SKF2015}\BibitemOpen
  \bibfield  {author} {\bibinfo {author} {\bibfnamefont {K.}~\bibnamefont
  {Sun}}, \bibinfo {author} {\bibfnamefont {K.}~\bibnamefont {Kumar}},\ and\
  \bibinfo {author} {\bibfnamefont {E.}~\bibnamefont {Fradkin}},\ }\bibfield
  {title} {\bibinfo {title} {Discretized {Abelian} {Chern-Simons} gauge theory
  on arbitrary graphs},\ }\href {https://doi.org/10.1103/PhysRevB.92.115148}
  {\bibfield  {journal} {\bibinfo  {journal} {Phys. Rev. B}\ }\textbf {\bibinfo
  {volume} {92}},\ \bibinfo {pages} {115148} (\bibinfo {year} {2015})},\
  \Eprint {https://arxiv.org/abs/1502.00641} {arXiv:1502.00641
  [cond-mat.str-el]} \BibitemShut {NoStop}\bibitem [{\citenamefont {Semenoff}(2026)}]{Semenoff2026}\BibitemOpen
  \bibfield  {author} {\bibinfo {author} {\bibfnamefont {G.~W.}\ \bibnamefont
  {Semenoff}},\ }\href@noop {} {\bibinfo {title} {Chiral edge modes from
  lattice {Chern-Simons} theory}} (\bibinfo {year} {2026}),\ \Eprint
  {https://arxiv.org/abs/2611.05663} {arXiv:2611.05663 [hep-th]} \BibitemShut
  {NoStop}\bibitem [{\citenamefont {Kantor}\ and\ \citenamefont
  {Susskind}(1991)}]{KantorSusskind1991}\BibitemOpen
  \bibfield  {author} {\bibinfo {author} {\bibfnamefont {R.}~\bibnamefont
  {Kantor}}\ and\ \bibinfo {author} {\bibfnamefont {L.}~\bibnamefont
  {Susskind}},\ }\bibfield  {title} {\bibinfo {title} {A lattice model of
  fractional statistics},\ }\href {https://doi.org/10.1142/S0217979291001073}
  {\bibfield  {journal} {\bibinfo  {journal} {Int. J. Mod. Phys. B}\ }\textbf
  {\bibinfo {volume} {5}},\ \bibinfo {pages} {2701} (\bibinfo {year}
  {1991})}\BibitemShut {NoStop}\bibitem [{\citenamefont {Chen}(2021)}]{Chen2021}\BibitemOpen
  \bibfield  {author} {\bibinfo {author} {\bibfnamefont {J.-Y.}\ \bibnamefont
  {Chen}},\ }\bibfield  {title} {\bibinfo {title} {{Abelian} topological order
  on lattice enriched with electromagnetic background},\ }\href
  {https://doi.org/10.1007/s00220-020-03927-6} {\bibfield  {journal} {\bibinfo
  {journal} {Commun. Math. Phys.}\ }\textbf {\bibinfo {volume} {381}},\
  \bibinfo {pages} {293} (\bibinfo {year} {2021})},\ \Eprint
  {https://arxiv.org/abs/1902.06756} {arXiv:1902.06756 [cond-mat.str-el]}
  \BibitemShut {NoStop}\bibitem [{\citenamefont {Banks}\ and\ \citenamefont
  {Zhang}(2022)}]{BanksZhang2021}\BibitemOpen
  \bibfield  {author} {\bibinfo {author} {\bibfnamefont {T.}~\bibnamefont
  {Banks}}\ and\ \bibinfo {author} {\bibfnamefont {B.}~\bibnamefont {Zhang}},\
  }\bibfield  {title} {\bibinfo {title} {Lattice {BF} theory, dumbbells, and
  composite fermions},\ }\href
  {https://doi.org/10.1016/j.nuclphysb.2022.115877} {\bibfield  {journal}
  {\bibinfo  {journal} {Nucl. Phys. B}\ }\textbf {\bibinfo {volume} {981}},\
  \bibinfo {pages} {115877} (\bibinfo {year} {2022})},\ \Eprint
  {https://arxiv.org/abs/2112.08316} {arXiv:2112.08316 [hep-th]} \BibitemShut
  {NoStop}\bibitem [{\citenamefont {Das}\ \emph {et~al.}(2023)\citenamefont {Das},
  \citenamefont {Kumar}, \citenamefont {Maity},\ and\ \citenamefont
  {Tripathi}}]{Das2023}\BibitemOpen
  \bibfield  {author} {\bibinfo {author} {\bibfnamefont {J.}~\bibnamefont
  {Das}}, \bibinfo {author} {\bibfnamefont {A.}~\bibnamefont {Kumar}}, \bibinfo
  {author} {\bibfnamefont {A.}~\bibnamefont {Maity}},\ and\ \bibinfo {author}
  {\bibfnamefont {V.}~\bibnamefont {Tripathi}},\ }\bibfield  {title} {\bibinfo
  {title} {{Jordan-Wigner} fermionization of quantum spin systems on arbitrary
  two-dimensional lattices: {A} mutual {Chern-Simons} approach},\ }\href
  {https://doi.org/10.1103/PhysRevB.108.085110} {\bibfield  {journal} {\bibinfo
   {journal} {Phys. Rev. B}\ }\textbf {\bibinfo {volume} {108}},\ \bibinfo
  {pages} {085110} (\bibinfo {year} {2023})},\ \Eprint
  {https://arxiv.org/abs/2210.07718} {arXiv:2210.07718} \BibitemShut {NoStop}\bibitem [{\citenamefont {Cho}\ \emph {et~al.}(2014)\citenamefont {Cho},
  \citenamefont {You},\ and\ \citenamefont {Fradkin}}]{CYF2014}\BibitemOpen
  \bibfield  {author} {\bibinfo {author} {\bibfnamefont {G.~Y.}\ \bibnamefont
  {Cho}}, \bibinfo {author} {\bibfnamefont {Y.}~\bibnamefont {You}},\ and\
  \bibinfo {author} {\bibfnamefont {E.}~\bibnamefont {Fradkin}},\ }\bibfield
  {title} {\bibinfo {title} {Geometry of fractional quantum {Hall} fluids},\
  }\href {https://doi.org/10.1103/PhysRevB.90.115139} {\bibfield  {journal}
  {\bibinfo  {journal} {Phys. Rev. B}\ }\textbf {\bibinfo {volume} {90}},\
  \bibinfo {pages} {115139} (\bibinfo {year} {2014})},\ \Eprint
  {https://arxiv.org/abs/1406.2700} {arXiv:1406.2700 [cond-mat.str-el]}
  \BibitemShut {NoStop}\bibitem [{\citenamefont {Gromov}\ \emph
  {et~al.}(2015{\natexlab{a}})\citenamefont {Gromov}, \citenamefont {Cho},
  \citenamefont {You}, \citenamefont {Abanov},\ and\ \citenamefont
  {Fradkin}}]{GCYAF2015}\BibitemOpen
  \bibfield  {author} {\bibinfo {author} {\bibfnamefont {A.}~\bibnamefont
  {Gromov}}, \bibinfo {author} {\bibfnamefont {G.~Y.}\ \bibnamefont {Cho}},
  \bibinfo {author} {\bibfnamefont {Y.}~\bibnamefont {You}}, \bibinfo {author}
  {\bibfnamefont {A.~G.}\ \bibnamefont {Abanov}},\ and\ \bibinfo {author}
  {\bibfnamefont {E.}~\bibnamefont {Fradkin}},\ }\bibfield  {title} {\bibinfo
  {title} {Framing anomaly in the effective theory of the fractional quantum
  {Hall} effect},\ }\href {https://doi.org/10.1103/PhysRevLett.114.016805}
  {\bibfield  {journal} {\bibinfo  {journal} {Phys. Rev. Lett.}\ }\textbf
  {\bibinfo {volume} {114}},\ \bibinfo {pages} {016805} (\bibinfo {year}
  {2015}{\natexlab{a}})},\ \Eprint {https://arxiv.org/abs/1410.6812}
  {arXiv:1410.6812 [cond-mat.str-el]} \BibitemShut {NoStop}\bibitem [{\citenamefont {Zhang}(2022)}]{Zhang2022}\BibitemOpen
  \bibfield  {author} {\bibinfo {author} {\bibfnamefont {B.}~\bibnamefont
  {Zhang}},\ }\bibfield  {title} {\bibinfo {title} {{Abelian} {Chern-Simons}
  gauge theory on the lattice},\ }\href
  {https://doi.org/10.1103/PhysRevD.105.014507} {\bibfield  {journal} {\bibinfo
   {journal} {Phys. Rev. D}\ }\textbf {\bibinfo {volume} {105}},\ \bibinfo
  {pages} {014507} (\bibinfo {year} {2022})},\ \Eprint
  {https://arxiv.org/abs/2109.13411} {arXiv:2109.13411} \BibitemShut {NoStop}\bibitem [{\citenamefont {Witten}(1989)}]{Witten1989}\BibitemOpen
  \bibfield  {author} {\bibinfo {author} {\bibfnamefont {E.}~\bibnamefont
  {Witten}},\ }\bibfield  {title} {\bibinfo {title} {Quantum field theory and
  the {Jones} polynomial},\ }\href {https://doi.org/10.1007/BF01217730}
  {\bibfield  {journal} {\bibinfo  {journal} {Commun. Math. Phys.}\ }\textbf
  {\bibinfo {volume} {121}},\ \bibinfo {pages} {351} (\bibinfo {year}
  {1989})}\BibitemShut {NoStop}\bibitem [{\citenamefont {Xu}\ and\ \citenamefont {Chen}(2025)}]{XuChen2025}\BibitemOpen
  \bibfield  {author} {\bibinfo {author} {\bibfnamefont {Z.-A.}\ \bibnamefont
  {Xu}}\ and\ \bibinfo {author} {\bibfnamefont {J.-Y.}\ \bibnamefont {Chen}},\
  }\bibfield  {title} {\bibinfo {title} {Lattice {Chern-Simons-Maxwell} theory
  and its chirality},\ }\href {https://doi.org/10.1007/JHEP08(2025)062}
  {\bibfield  {journal} {\bibinfo  {journal} {J. High Energy Phys.}\ }\textbf
  {\bibinfo {volume} {2025}}\bibfield  {number} {\bibinfo  {number} { (08)},\
  \bibinfo {pages} {062}},\ }\Eprint {https://arxiv.org/abs/2410.11034}
  {arXiv:2410.11034 [hep-th]} \BibitemShut {NoStop}\bibitem [{\citenamefont {Pryadko}\ and\ \citenamefont
  {Zhang}(1996)}]{PryadkoZhang1996}\BibitemOpen
  \bibfield  {author} {\bibinfo {author} {\bibfnamefont {L.~P.}\ \bibnamefont
  {Pryadko}}\ and\ \bibinfo {author} {\bibfnamefont {S.-C.}\ \bibnamefont
  {Zhang}},\ }\bibfield  {title} {\bibinfo {title} {Duality and universality
  for the {Chern-Simons} bosons},\ }\href
  {https://doi.org/10.1103/PhysRevB.54.4953} {\bibfield  {journal} {\bibinfo
  {journal} {Phys. Rev. B}\ }\textbf {\bibinfo {volume} {54}},\ \bibinfo
  {pages} {4953} (\bibinfo {year} {1996})}\BibitemShut {NoStop}\bibitem [{\citenamefont {Chen}\ \emph {et~al.}(2018)\citenamefont {Chen},
  \citenamefont {Kapustin},\ and\ \citenamefont
  {Radi{\v{c}}evi{\'c}}}]{CKR2018}\BibitemOpen
  \bibfield  {author} {\bibinfo {author} {\bibfnamefont {Y.-A.}\ \bibnamefont
  {Chen}}, \bibinfo {author} {\bibfnamefont {A.}~\bibnamefont {Kapustin}},\
  and\ \bibinfo {author} {\bibfnamefont {{\DJ}.}\ \bibnamefont
  {Radi{\v{c}}evi{\'c}}},\ }\bibfield  {title} {\bibinfo {title} {Exact
  bosonization in two spatial dimensions and a new class of lattice gauge
  theories},\ }\href {https://doi.org/10.1016/j.aop.2018.03.024} {\bibfield
  {journal} {\bibinfo  {journal} {Ann. Phys. (N.Y.)}\ }\textbf {\bibinfo
  {volume} {393}},\ \bibinfo {pages} {234} (\bibinfo {year} {2018})},\ \Eprint
  {https://arxiv.org/abs/1711.00515} {arXiv:1711.00515} \BibitemShut {NoStop}\bibitem [{\citenamefont {Radi{\v{c}}evi{\'c}}(2021)}]{Radicevic2021}\BibitemOpen
  \bibfield  {author} {\bibinfo {author} {\bibfnamefont {{\DJ}.}\ \bibnamefont
  {Radi{\v{c}}evi{\'c}}},\ }\href@noop {} {\bibinfo {title} {Confinement and
  flux attachment}} (\bibinfo {year} {2021}),\ \Eprint
  {https://arxiv.org/abs/2110.10169} {arXiv:2110.10169} \BibitemShut {NoStop}\bibitem [{\citenamefont {Polyakov}(1988)}]{Polyakov1988}\BibitemOpen
  \bibfield  {author} {\bibinfo {author} {\bibfnamefont {A.~M.}\ \bibnamefont
  {Polyakov}},\ }\bibfield  {title} {\bibinfo {title} {{Fermi-Bose}
  transmutations induced by gauge fields},\ }\href
  {https://doi.org/10.1142/S0217732388000398} {\bibfield  {journal} {\bibinfo
  {journal} {Mod. Phys. Lett. A}\ }\textbf {\bibinfo {volume} {3}},\ \bibinfo
  {pages} {325} (\bibinfo {year} {1988})}\BibitemShut {NoStop}\bibitem [{\citenamefont {Crane}\ \emph {et~al.}(2010)\citenamefont {Crane},
  \citenamefont {Desbrun},\ and\ \citenamefont {Schr{\"o}der}}]{CDS2010}\BibitemOpen
  \bibfield  {author} {\bibinfo {author} {\bibfnamefont {K.}~\bibnamefont
  {Crane}}, \bibinfo {author} {\bibfnamefont {M.}~\bibnamefont {Desbrun}},\
  and\ \bibinfo {author} {\bibfnamefont {P.}~\bibnamefont {Schr{\"o}der}},\
  }\bibfield  {title} {\bibinfo {title} {Trivial connections on discrete
  surfaces},\ }\href {https://doi.org/10.1111/j.1467-8659.2010.01761.x}
  {\bibfield  {journal} {\bibinfo  {journal} {Comput. Graph. Forum}\ }\textbf
  {\bibinfo {volume} {29}},\ \bibinfo {pages} {1525} (\bibinfo {year}
  {2010})}\BibitemShut {NoStop}\bibitem [{\citenamefont {Kn{\"o}ppel}\ \emph {et~al.}(2013)\citenamefont
  {Kn{\"o}ppel}, \citenamefont {Crane}, \citenamefont {Pinkall},\ and\
  \citenamefont {Schr{\"o}der}}]{KCPS2013}\BibitemOpen
  \bibfield  {author} {\bibinfo {author} {\bibfnamefont {F.}~\bibnamefont
  {Kn{\"o}ppel}}, \bibinfo {author} {\bibfnamefont {K.}~\bibnamefont {Crane}},
  \bibinfo {author} {\bibfnamefont {U.}~\bibnamefont {Pinkall}},\ and\ \bibinfo
  {author} {\bibfnamefont {P.}~\bibnamefont {Schr{\"o}der}},\ }\bibfield
  {title} {\bibinfo {title} {Globally optimal direction fields},\ }\href
  {https://doi.org/10.1145/2461912.2462005} {\bibfield  {journal} {\bibinfo
  {journal} {ACM Trans. Graph.}\ }\textbf {\bibinfo {volume} {32}},\ \bibinfo
  {pages} {59} (\bibinfo {year} {2013})}\BibitemShut {NoStop}\bibitem [{\citenamefont {Keller}(2017)}]{Keller}\BibitemOpen
  \bibfield  {author} {\bibinfo {author} {\bibfnamefont {M.}~\bibnamefont
  {Keller}},\ }\bibfield  {title} {\bibinfo {title} {Geometric and spectral
  consequences of curvature bounds on tessellations},\ }in\ \href
  {https://doi.org/10.1007/978-3-319-58002-9_6} {\emph {\bibinfo {booktitle}
  {Modern Approaches to Discrete Curvature}}},\ \bibinfo {series and number}
  {Lecture Notes in Mathematics},\ \bibinfo {editor} {edited by\ \bibinfo
  {editor} {\bibfnamefont {L.}~\bibnamefont {Najman}}\ and\ \bibinfo {editor}
  {\bibfnamefont {P.}~\bibnamefont {Romon}}}\ (\bibinfo  {publisher} {Springer
  International Publishing},\ \bibinfo {address} {Cham},\ \bibinfo {year}
  {2017})\ pp.\ \bibinfo {pages} {175--209},\ \Eprint
  {https://arxiv.org/abs/1612.08676} {arXiv:1612.08676 [math.MG]} \BibitemShut
  {NoStop}\bibitem [{\citenamefont {Gromov}\ \emph
  {et~al.}(2015{\natexlab{b}})\citenamefont {Gromov}, \citenamefont {Cho},
  \citenamefont {You}, \citenamefont {Abanov},\ and\ \citenamefont
  {Fradkin}}]{GCYAF2015E}\BibitemOpen
  \bibfield  {author} {\bibinfo {author} {\bibfnamefont {A.}~\bibnamefont
  {Gromov}}, \bibinfo {author} {\bibfnamefont {G.~Y.}\ \bibnamefont {Cho}},
  \bibinfo {author} {\bibfnamefont {Y.}~\bibnamefont {You}}, \bibinfo {author}
  {\bibfnamefont {A.~G.}\ \bibnamefont {Abanov}},\ and\ \bibinfo {author}
  {\bibfnamefont {E.}~\bibnamefont {Fradkin}},\ }\bibfield  {title} {\bibinfo
  {title} {Erratum: Framing anomaly in the effective theory of the fractional
  quantum {Hall} effect [{Phys. Rev. Lett.} \textbf{114}, 016805 (2015)]},\
  }\href {https://doi.org/10.1103/PhysRevLett.114.149902} {\bibfield  {journal}
  {\bibinfo  {journal} {Phys. Rev. Lett.}\ }\textbf {\bibinfo {volume} {114}},\
  \bibinfo {pages} {149902} (\bibinfo {year} {2015}{\natexlab{b}})}\BibitemShut
  {NoStop}\bibitem [{\citenamefont {Xu}\ and\ \citenamefont {Chen}(2026)}]{XuChen2026}\BibitemOpen
  \bibfield  {author} {\bibinfo {author} {\bibfnamefont {Z.-A.}\ \bibnamefont
  {Xu}}\ and\ \bibinfo {author} {\bibfnamefont {J.-Y.}\ \bibnamefont {Chen}},\
  }\bibfield  {title} {\bibinfo {title} {Framing anomaly in lattice
  {Chern-Simons-Maxwell} theory},\ }\href {https://doi.org/10.1103/hyz3-3kxh}
  {\bibfield  {journal} {\bibinfo  {journal} {Phys. Rev. Lett.}\ }\textbf
  {\bibinfo {volume} {137}},\ \bibinfo {pages} {191603} (\bibinfo {year}
  {2026})},\ \Eprint {https://arxiv.org/abs/2601.04318} {arXiv:2601.04318
  [hep-th]} \BibitemShut {NoStop}\bibitem [{\citenamefont {Murthy}\ and\ \citenamefont
  {Shankar}(2003)}]{MurthyShankar2003}\BibitemOpen
  \bibfield  {author} {\bibinfo {author} {\bibfnamefont {G.}~\bibnamefont
  {Murthy}}\ and\ \bibinfo {author} {\bibfnamefont {R.}~\bibnamefont
  {Shankar}},\ }\bibfield  {title} {\bibinfo {title} {{Hamiltonian} theories of
  the fractional quantum {Hall} effect},\ }\href
  {https://doi.org/10.1103/RevModPhys.75.1101} {\bibfield  {journal} {\bibinfo
  {journal} {Rev. Mod. Phys.}\ }\textbf {\bibinfo {volume} {75}},\ \bibinfo
  {pages} {1101} (\bibinfo {year} {2003})},\ \Eprint
  {https://arxiv.org/abs/cond-mat/0205326} {arXiv:cond-mat/0205326}
  \BibitemShut {NoStop}\bibitem [{\citenamefont {Iengo}\ and\ \citenamefont {Li}(1994)}]{IengoLi1994}\BibitemOpen
  \bibfield  {author} {\bibinfo {author} {\bibfnamefont {R.}~\bibnamefont
  {Iengo}}\ and\ \bibinfo {author} {\bibfnamefont {D.}~\bibnamefont {Li}},\
  }\bibfield  {title} {\bibinfo {title} {Quantum mechanics and quantum {Hall}
  effect on {Riemann} surfaces},\ }\href
  {https://doi.org/10.1016/0550-3213(94)90010-8} {\bibfield  {journal}
  {\bibinfo  {journal} {Nucl. Phys. B}\ }\textbf {\bibinfo {volume} {413}},\
  \bibinfo {pages} {735} (\bibinfo {year} {1994})},\ \Eprint
  {https://arxiv.org/abs/hep-th/9307011} {arXiv:hep-th/9307011} \BibitemShut
  {NoStop}\bibitem [{\citenamefont {Simon}\ and\ \citenamefont
  {Halperin}(1994)}]{SimonHalperin1994}\BibitemOpen
  \bibfield  {author} {\bibinfo {author} {\bibfnamefont {S.~H.}\ \bibnamefont
  {Simon}}\ and\ \bibinfo {author} {\bibfnamefont {B.~I.}\ \bibnamefont
  {Halperin}},\ }\bibfield  {title} {\bibinfo {title} {Response function of the
  fractional quantized {Hall} state on a sphere. {I}. {Fermion} {Chern-Simons}
  theory},\ }\href {https://doi.org/10.1103/PhysRevB.50.1807} {\bibfield
  {journal} {\bibinfo  {journal} {Phys. Rev. B}\ }\textbf {\bibinfo {volume}
  {50}},\ \bibinfo {pages} {1807} (\bibinfo {year} {1994})},\ \Eprint
  {https://arxiv.org/abs/cond-mat/9402089} {arXiv:cond-mat/9402089}
  \BibitemShut {NoStop}\bibitem [{\citenamefont {Pu}\ \emph {et~al.}(2017)\citenamefont {Pu},
  \citenamefont {Wu},\ and\ \citenamefont {Jain}}]{PuWuJain2017}\BibitemOpen
  \bibfield  {author} {\bibinfo {author} {\bibfnamefont {S.}~\bibnamefont
  {Pu}}, \bibinfo {author} {\bibfnamefont {Y.-H.}\ \bibnamefont {Wu}},\ and\
  \bibinfo {author} {\bibfnamefont {J.~K.}\ \bibnamefont {Jain}},\ }\bibfield
  {title} {\bibinfo {title} {Composite fermions on a torus},\ }\href
  {https://doi.org/10.1103/PhysRevB.96.195302} {\bibfield  {journal} {\bibinfo
  {journal} {Phys. Rev. B}\ }\textbf {\bibinfo {volume} {96}},\ \bibinfo
  {pages} {195302} (\bibinfo {year} {2017})},\ \Eprint
  {https://arxiv.org/abs/1708.08816} {arXiv:1708.08816 [cond-mat.str-el]}
  \BibitemShut {NoStop}\bibitem [{\citenamefont {Haldane}(1983)}]{Haldane1983}\BibitemOpen
  \bibfield  {author} {\bibinfo {author} {\bibfnamefont {F.~D.~M.}\
  \bibnamefont {Haldane}},\ }\bibfield  {title} {\bibinfo {title} {Fractional
  quantization of the {Hall} effect: {A} hierarchy of incompressible quantum
  fluid states},\ }\href {https://doi.org/10.1103/PhysRevLett.51.605}
  {\bibfield  {journal} {\bibinfo  {journal} {Phys. Rev. Lett.}\ }\textbf
  {\bibinfo {volume} {51}},\ \bibinfo {pages} {605} (\bibinfo {year}
  {1983})}\BibitemShut {NoStop}\bibitem [{\citenamefont {Wen}\ and\ \citenamefont {Zee}(1992)}]{WenZee1992}\BibitemOpen
  \bibfield  {author} {\bibinfo {author} {\bibfnamefont {X.~G.}\ \bibnamefont
  {Wen}}\ and\ \bibinfo {author} {\bibfnamefont {A.}~\bibnamefont {Zee}},\
  }\bibfield  {title} {\bibinfo {title} {Shift and spin vector: {New}
  topological quantum numbers for the {Hall} fluids},\ }\href
  {https://doi.org/10.1103/PhysRevLett.69.953} {\bibfield  {journal} {\bibinfo
  {journal} {Phys. Rev. Lett.}\ }\textbf {\bibinfo {volume} {69}},\ \bibinfo
  {pages} {953} (\bibinfo {year} {1992})},\ \bibinfo {note} {erratum:
  \textbf{69}, 3000 (1992)}\BibitemShut {NoStop}\bibitem [{\citenamefont {Kobayashi}\ \emph {et~al.}(2025)\citenamefont
  {Kobayashi}, \citenamefont {Zhang}, \citenamefont {Manjunath},\ and\
  \citenamefont {Barkeshli}}]{Kobayashi2025}\BibitemOpen
  \bibfield  {author} {\bibinfo {author} {\bibfnamefont {R.}~\bibnamefont
  {Kobayashi}}, \bibinfo {author} {\bibfnamefont {Y.}~\bibnamefont {Zhang}},
  \bibinfo {author} {\bibfnamefont {N.}~\bibnamefont {Manjunath}},\ and\
  \bibinfo {author} {\bibfnamefont {M.}~\bibnamefont {Barkeshli}},\ }\bibfield
  {title} {\bibinfo {title} {Crystalline invariants of fractional {Chern}
  insulators},\ }\href {https://doi.org/10.1103/8bpm-qbzp} {\bibfield
  {journal} {\bibinfo  {journal} {Phys. Rev. B}\ }\textbf {\bibinfo {volume}
  {112}},\ \bibinfo {pages} {035147} (\bibinfo {year} {2025})}\BibitemShut
  {NoStop}\bibitem [{\citenamefont {Zhang}\ and\ \citenamefont
  {Barkeshli}(2025)}]{ZhangBarkeshli2025}\BibitemOpen
  \bibfield  {author} {\bibinfo {author} {\bibfnamefont {Y.}~\bibnamefont
  {Zhang}}\ and\ \bibinfo {author} {\bibfnamefont {M.}~\bibnamefont
  {Barkeshli}},\ }\bibfield  {title} {\bibinfo {title} {Fractionally quantized
  electric polarization and discrete shift of crystalline fractional {Chern}
  insulators},\ }\href {https://doi.org/10.1103/qslx-ybf6} {\bibfield
  {journal} {\bibinfo  {journal} {Phys. Rev. B}\ }\textbf {\bibinfo {volume}
  {112}},\ \bibinfo {pages} {035145} (\bibinfo {year} {2025})}\BibitemShut
  {NoStop}\bibitem [{\citenamefont {Wang}(2026)}]{Zenodo}\BibitemOpen
  \bibfield  {author} {\bibinfo {author} {\bibfnamefont {J.}~\bibnamefont
  {Wang}},\ }\href {https://doi.org/10.5281/zenodo.25622182} {\bibinfo {title}
  {Code and data for ``{Spin connection of composite fermions from lattice flux
  attachment}''}},\ \bibinfo {howpublished} {Zenodo} (\bibinfo {year} {2026}),\
  \bibinfo {note} {\url{https://doi.org/10.5281/zenodo.25622182}}\BibitemShut
  {NoStop}\bibitem [{\citenamefont {Pinkall}\ and\ \citenamefont
  {Polthier}(1993)}]{PinkallPolthier1993}\BibitemOpen
  \bibfield  {author} {\bibinfo {author} {\bibfnamefont {U.}~\bibnamefont
  {Pinkall}}\ and\ \bibinfo {author} {\bibfnamefont {K.}~\bibnamefont
  {Polthier}},\ }\bibfield  {title} {\bibinfo {title} {Computing discrete
  minimal surfaces and their conjugates},\ }\href
  {https://doi.org/10.1080/10586458.1993.10504266} {\bibfield  {journal}
  {\bibinfo  {journal} {Exp. Math.}\ }\textbf {\bibinfo {volume} {2}},\
  \bibinfo {pages} {15} (\bibinfo {year} {1993})}\BibitemShut {NoStop}\end{thebibliography}
\end{document}